\documentclass[12pt,a4paper]{iopart}
\makeatletter
\@ifundefined{equation*}{}{%
  \expandafter\let\csname equation*\endcsname\relax
  \expandafter\let\csname endequation*\endcsname\relax
}
\renewcommand\subsubsection{\@startsection{subsubsection}{3}{\z@}%
                                     {-3.25ex\@plus -1ex \@minus -.2ex}%
                                     {1.0ex \@plus .2ex}%
                                     {\reset@font\normalsize\itshape\raggedright}}
\def\@makefnmark{\hbox{\textsuperscript{\ensuremath{\fnsymbol{footnote}}}}}
\makeatother
\usepackage{tabularx}
\usepackage{graphicx}
\usepackage{amsmath}
\usepackage{iopams}
\usepackage{times}
\usepackage{tikz}
\usepackage[hidelinks]{hyperref}
\usepackage{orcidlink}
\usetikzlibrary{arrows.meta, positioning, calc}
\usepackage{comment}
\usepackage{xcolor}
\usepackage[
  backend=biber,
  style=numeric-comp, 
  sorting=none,       
  sortcites=true,     
  defernumbers=true   
]{biblatex}
\newcommand{\mname}[1]{\texttt{#1}}

\begin{document}

\title{A Large-Scale Study of Encoding, Embedding, and Annealing Strategies for Aircraft Container Loading on D-Wave Systems}

\author{%
David Headley\,\orcidlink{0000-0002-5216-0343}$^1$,
Manav Babel\,\orcidlink{0009-0002-0970-0962}$^2$,
Konstantinos Georgopoulos\,\orcidlink{0000-0002-1481-2347}$^2$,
Thomas Groß\,\orcidlink{0000-0002-7766-2454}$^1$,
Alan Mott\,\orcidlink{0009-0001-2774-8938}$^3$,
Salvatore Sinno\,\orcidlink{0009-0002-9177-5161}$^{3,1}$ and
Nicholas~Chancellor\,\orcidlink{0000-0002-1293-0761}$^1$}

\address{$^1$ School of Computing, Newcastle University, 1 Science Square, Newcastle upon Tyne, NE4~5TG, UK}
\address{$^2$ National Quantum Computing Centre, Harwell Campus, Didcot, Oxfordshire, OX11~0QX, UK}
\address{$^3$ Unisys UK Ltd, Milton Keynes, MK17~8LX, UK}
\ead{david.headley@newcastle.ac.uk}

\begin{abstract}
    Passenger airlines supplement ticket sales through transiting air cargo. Selecting which cargo should be taken aboard, and how best to arrange cargo on an aircraft can form \textsc{np}-hard optimisation problems amenable to approximate solution by D-Wave quantum annealers. We focus on a simplified two-phase aircraft container loading problem and carry out a large-scale study of the performance of D-Wave quantum annealers relative to classical solvers. We compare methods for encoding problems, embedding on hardware, setting penalty strengths, and mode of operation using warm-starts. The main findings of the study are domain wall encodings providing improved performance, returning feasible solutions at greater rate and quality. We find advantages to the use of clique embedding in the probability of obtaining a valid embedding at large sizes, providing qualitatively different embeddings with lower average chain lengths. Classical solvers remain stronger overall with annealers improving on a greedy solver baseline for smaller problems. We present an openly available dataset of $842{,}900$ problem-instance records collected on two D-Wave quantum processing units. This work analyses the $427{,}700$ records associated with the \texttt{Advantage\_system6} device, $111{,}800$ in phase 1 and $315{,}900$ in phase 2, collected with $1000$ reads per annealing call for varying solver configurations across the two problem phases, demonstrating best practices and expected improvements in performance for varying implementation decisions.
\end{abstract}

\tableofcontents

\makeatletter
\pagestyle{headings}
\renewcommand{\sectionmark}[1]{\markboth{#1}{#1}}
\makeatother

\section{Introduction}

\begin{figure}
   \centering
   \includegraphics[width=12cm,trim=2mm 2mm 2mm 2mm,clip]{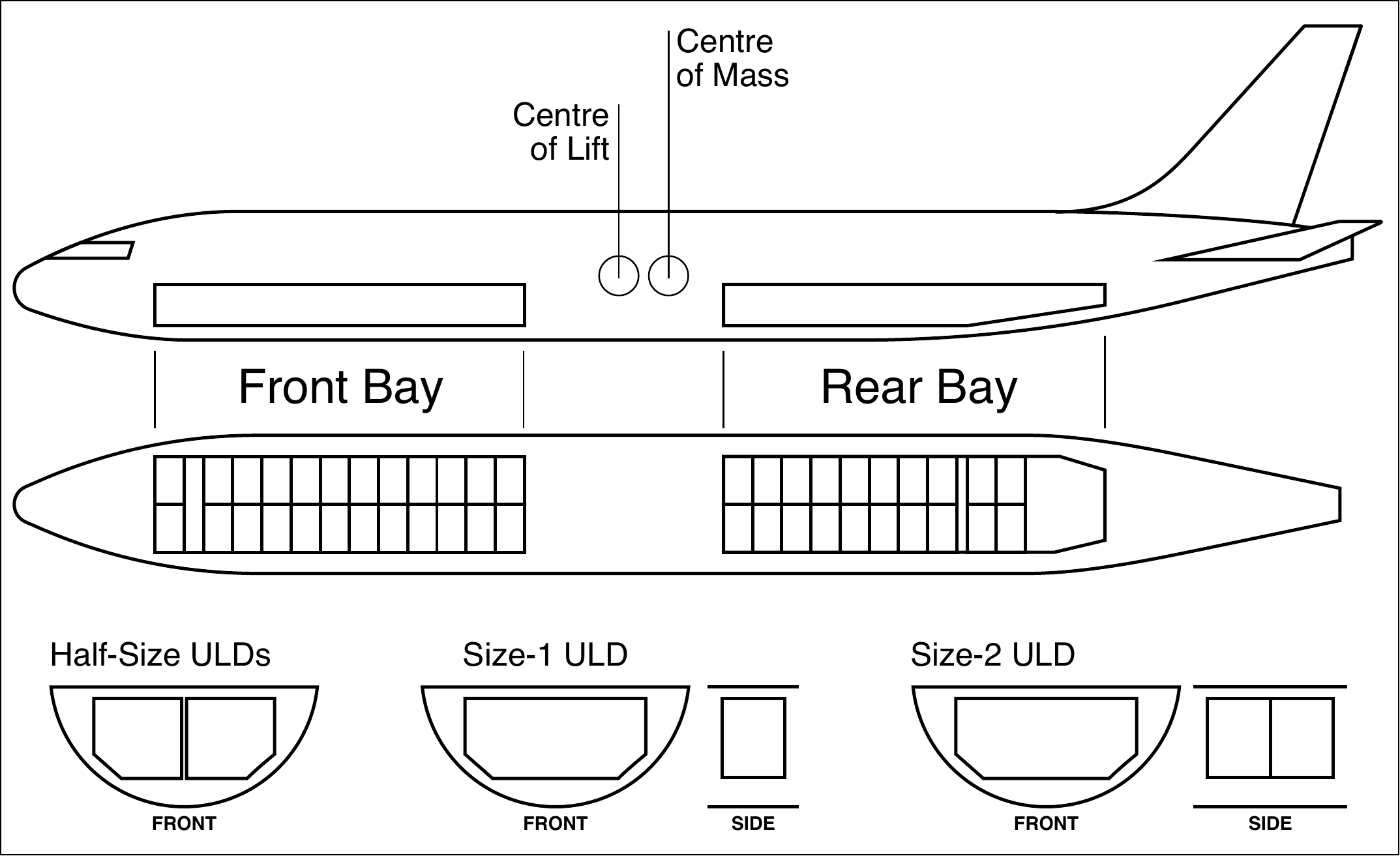}
   \caption{A simplified schematic of a cargo bay layout on a commercial flight.}
   \label{fig:plane_schematic}
\end{figure}

Approximately $33\%$ of the value of the world's traded goods are transited via air cargo~\cite{iata_value_air_cargo}. Around $50\%$ of this air freight is carried in the cargo holds of passenger aircraft~\cite{iata2024slots} in ULD (Unit Load Device) containers (Figure~\ref{fig:plane_schematic}). Efficiently allocating goods both between and within aircraft while adhering to constraints and regulations is a complex task with direct impacts on operational costs, safety and compliance, with imbalanced or improperly distributed cargo posing significant risks to flight stability and overall airworthiness.

Quantum annealers developed by D-Wave are the largest-scale available devices that make use of quantum mechanical effects to solve problems of interest. Many different applications have been proposed. For example, a Volkswagen study investigated traffic flow optimisation on annealers \cite{neukart2017traffic}; Ikeda \etal considered nurse scheduling under shift-coverage constraints~\cite{ikeda2019application}; and Venturelli \etal studied job shop scheduling, where multiple machines must complete jobs subject to ordering and concurrency requirements~\cite{venturelli2015quantum}. Financial institutions have explored optimal trading and portfolio optimisation problems~\cite{rosenberg2015solving, grant2021benchmarking}, in which correlated assets must be balanced to maximise return for a given level of risk. Finally, in the airline domain, Stollenwerk \etal examined flight gate assignment as a quadratic unconstrained binary optimisation (QUBO) problem, aiming to minimise passenger transit times within airports~\cite{stollenwerk2019flight}.

For the specific application of air transport logistics, the aircraft loading problem was considered as a problem in the Airbus Quantum Computing Challenge \cite{AirbusPS5ALO}. Pilon \etal published their solution to the loading problem~\cite{pilon2021aircraft}, which provides a single-formulation case study that includes shear-force constraints not considered in this work. More recent work has continued to study aircraft load optimisation from the QUBO-modelling perspective---Gatti \etal \cite{gatti2024qubo} provide a formulation specific to an airframe, incorporating centre of gravity and structural constraints to maximise profit directly, whereas payload mass is used here as a proxy for value. The material presented in this work is, therefore, not the introduction of a new aircraft-loading problem, but the use of this real-world setting as a test bed for the various choices one might make when formulating such a problem for use with an annealer. Building on this line of research, this study evaluates D-Wave quantum annealing against classical solvers on two problem types: ULD selection and optimal placement. It benchmarks encoding, embedding, penalty-tuning, and the choice of forward or reverse annealing, which are relevant to deployed D-Wave systems, and presents a large-scale dataset of annealer performance across broad combinations of problem sizes and experimental conditions.

\section{Problem Formulation}

We formulate the problem of loading aircraft holds with ULDs in two parts, the first being to select ULDs to take aboard a given aircraft. The second, then, is to arrange ULDs inside an aircraft while minimising the mechanical moment applied to the plane by the centre of mass of the cargo. This moment minimisation is a simplified proxy for cargo-balance objectives that are, in practice, relevant to safe operation and fuel economy.

\subsection{Phase 1}

The cargo bay of the plane is defined to have cargo bay-length $L$ with a maximum weight capacity of $W$. We model $n$ ULDs indexed $i \in \{0,\ldots,n-1\}$, each occupying a number of bays $s_i$ sampled uniformly from $\{\frac12, 1, 2\}$. For each ULD, an integer mass density $d_i$ is sampled uniformly from $\{90,\ldots,249\}$, and its mass is set to $m_i=\lfloor d_i s_i\rfloor$.

The problem is then defined by $n$ logical variables describing whether a given ULD is selected for inclusion in the plane's hold. As such, a variable $x_i\in \{0,1\}$ denotes the inclusion of ULD $i$. The objective of the problem is then to maximise the weight (as a proxy to value) of ULDs aboard, while ensuring that the sum of the weights and sizes of these ULDs do not exceed the limitations of the aircraft. Specifically,
\begin{equation}
    \mathrm{Maximise}\quad \sum_{i=0}^{n-1} m_ix_i, 
\end{equation}
subject to a mass limit
\begin{equation}
    \sum_{i=0}^{n-1} m_ix_i \leq W ,
\end{equation}
and size limit
\begin{equation}
    \sum_{i=0}^{n-1} s_i x_i \leq L.
\end{equation}

\subsubsection{QUBO formulation}

For solution on a quantum annealer that can take only unconstrained quadratically coupled binary variables, one must include ancillary variables to enforce the constraints.

We can write the size constraint as an equality by introducing a slack variable:
\begin{equation}
    \sum_{i=0}^{n-1} s_ix_i \leq L \to \sum_{i=0}^{n-1} s_ix_i + K = L,
\end{equation}
where the required slack $K$ takes integer values on the interval $[0,L]$. A binary encoding may extend the represented range above $L$. Such values cannot satisfy the equality because the selected-length sum is non-negative, so they introduce no additional feasible selections. Values of $K$ below $0$, however, would allow the sum of lengths to exceed the length of the cargo bay, and therefore the lower bound $K=0$ must be enforced.

We can denote the number of bits required to represent any number on the interval $[0,L]$  as $n_L = \lceil \log_2(L+1) \rceil$. Extending this range in the domain where allowed, we can, for convenience, define $K \in [0, 2^{n_L} -1]$ by the sum over binary values:
\begin{equation}
    K = \sum_{\eta = 0}^{n_L - 1} 2^\eta l_\eta,
\end{equation}
where $l_\eta \in \{0,1\}$. In full we have:
\begin{equation}
\sum_{i=0}^{n-1} s_ix_i + \sum_{\eta=0}^{n_L -1} 2^\eta l_\eta - L = 0,
\end{equation}
which can be squared and assigned a multiplier to a penalty Hamiltonian term:
\begin{equation}
    \hat{\mathcal{H}}_{\mathrm{L}} = \left[\sum_{i=0}^{n-1} s_i\hat x_i + \sum_{\eta=0}^{n_L -1} 2^\eta \hat l_\eta - L\right] ^2,
\end{equation}
Because the slack register is integer-valued, this penalty cannot vanish when the selected ULDs have a half-integer total size: the closest slack assignment leaves a residual of magnitude $\frac12$, which contributes one quarter of the size-constraint penalty coefficient to the total energy. Such selections remain feasible but are energetically disfavoured by the annealer. To mitigate this issue in future implementations, the entire expression could be doubled, requiring an additional bit of precision for the size constraint.
The mass constraint is treated analogously. Writing $n_W = \lceil \log_2(W+1) \rceil$ and $K_W = \sum_{\eta=0}^{n_W-1} 2^\eta w_\eta$, we obtain:
\begin{equation}
    \hat{\mathcal{H}}_{\mathrm{W}} = \left[\sum_{i=0}^{n-1} m_i\hat x_i + \sum_{\eta=0}^{n_W -1} 2^\eta \hat w_\eta - W\right]^2.
\end{equation}
Note that the binary operator $\hat x_i$ can be expressed in terms of the Pauli operator $Z_i$ as $\frac12(Z_i + I)$ on the associated qubit.

Before adding the constraint terms, the payload-mass maximisation objective is encoded as:
\begin{equation}
    \hat{\mathcal{H}}_{\mathrm{Objective}} = -\sum_{i=0}^{n-1}m_i\hat{x}_i,
\end{equation}
and the total Hamiltonian applied to the device is:
\begin{equation}
    \hat{\mathcal{H}}_\mathrm{Total} = \hat{\mathcal{H}}_{\mathrm{Objective}} + \gamma_\mathrm{W}\hat{\mathcal{H}}_{\mathrm{W}} + \gamma_\mathrm{L}\hat{\mathcal{H}}_{\mathrm{L}}.
\end{equation}
The squared constraint terms fully connect the $n$ selection variables. Each slack-variable register is fully connected internally and to the selection-variable core, but the two registers are not connected to one another.

\begin{figure}
    \centering
    \includegraphics{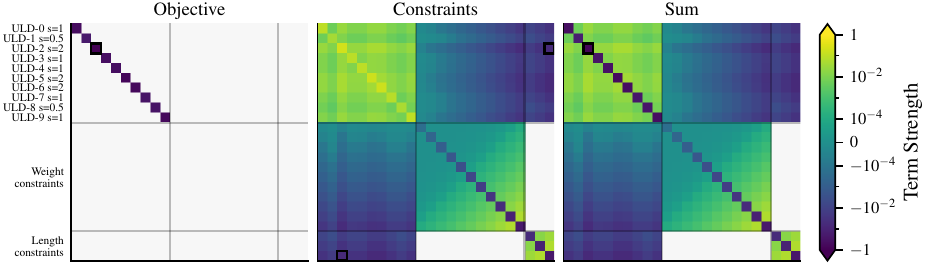}
    \caption{Representative phase-1 Ising matrices for a 10-ULD instance with $L=6$. Columns show the objective term, the sum of the weight and length constraint terms, and the combined Hamiltonian after conversion from QUBO form. Rows and columns are ordered by ULD selection variables, weight-slack variables, and length-slack variables. Colours indicate signed term strength on a symmetric logarithmic scale, normalised across the three panels, and black outlines mark the range-limiting matrix entries.}\label{fig:phase1_panel}
\end{figure}

Representative objective, constraint, and combined Ising matrices for phase 1 are shown in Figure~\ref{fig:phase1_panel}.

\subsubsection{The role of precision in knapsack-type problems}\label{sec:phase1-hardness}

The number of qubits in the Hamiltonian is $n+n_L+n_W$, where the slack-register sizes depend on the precision with which masses and lengths are represented on device. We use a minimum represented increment of $1$ for both quantities. This gives greater precision than is likely necessary for mass and produces the half-integer size residual described above. Since the experiments set $W=200L$, the mass register requires $n_W=\lceil\log_2(200L+1)\rceil$ qubits.

The hardness of this loading problem may, as in related number-partitioning and knapsack problems, depend materially on coefficient precision. The generated masses range from $45$ to $498$ and therefore require at most $9$ bits to represent, regardless of the number of ULDs involved. For random number-partitioning ensembles, the ratio of coefficient bit depth to the number of variables governs a well-known typical-case phase transition near unity~\cite{mertens1998phase}. Since this ratio decreases here as the number of ULDs increases at fixed precision, analogous behaviour is plausible, but is not rigorously established in this work.

\subsection{Phase 2}

In phase 2 we are concerned with the placement of ULDs, preselected via the solution of the problem in phase 1, to positions in the aircraft cargo bay, minimising the applied mechanical moment to the airframe.

Here, $n$ denotes the number of ULDs carried forward from phase 1, with sizes and masses fixed by that selection. We allocate to each ULD an array of logical variables describing whether it is placed in a given location. As such, $x_{ij} \in \{0,1\}$ is $1$ if ULD $i$ is placed in bay $j$ and $0$ otherwise. The objective is then to minimise deviation of the centre of mass, and therefore the applied mechanical moment, of the ULDs:
\begin{equation}
    \mathrm{Minimise} \quad \left| \sum_{i=0}^{n-1}\sum_{j=0}^{L-1} \frac{m_ix_{ij}}{2^{\delta_{s_i, 2}}} \left(j - \frac{L-1}{2} \right)   \right|,
\end{equation}
where the Kronecker delta:
\begin{equation}
\delta_{a,b} = \begin{cases}
1 & \text{if } a = b \\
0 & \text{if } a \neq b.
\end{cases}
\end{equation}
halves the contribution from the size-$2$ ULD mass which would otherwise be counted twice.

This objective must be minimised subject to constraints on the ULDs and encoding of ULD positions. Firstly, a ULD may only be present in a number of bays associated with its size. That is, 
\begin{equation}
    \forall i \quad \sum_{j=0}^{L-1}x_{ij} =\lceil s_i\rceil. \label{no_overplacing}
\end{equation}
Secondly, the total occupation of each bay must not exceed one,
\begin{equation}\label{bay_not_overfull}
    \forall j \quad \sum_{i=0}^{n-1}\frac{s_i x_{ij}}{2^{\delta_{s_i, 2}}} \leq 1,
\end{equation}
and finally, when a ULD has size greater than $1$, its parts must remain together. For a size-$2$ ULD, the alternating signed position sum below has magnitude $1$ exactly when the two occupied bays are adjacent. Non-adjacent placements produce a larger magnitude. So for the size-$2$ ULD case:
\begin{equation}\label{size_2_together}
    \forall i\quad  \mathrm{s.t.}\quad s_i = 2 \quad  -1 \leq \sum_{j=0}^{L-1} x_{ij} j (-1)^{j} \leq 1.
\end{equation}

\subsubsection{QUBO formulation}\label{sec:phase2-qubo-formulation}

To formulate a QUBO for phase 2 the objective function can be straightforwardly squared to obtain the Hamiltonian term:
\begin{equation}
    \hat{\mathcal{H}}_\mathrm{Objective} = \left[ \sum_{i=0}^{n-1}\sum_{j=0}^{L-1} \frac{m_i\hat x_{ij}}{2^{\delta_{s_i, 2}}} \left(j - \frac{L-1}{2} \right) \right]^2.
\end{equation}
The constraint in Equation~\ref{no_overplacing} can be expressed as a quadratic penalty:
\begin{equation}
    \hat{\mathcal{H}}_{\mathrm{Hot}} = \sum_i\left[ \sum_j x_{ij} - \lceil s_i\rceil \right]^2,
\end{equation}
which acts as a one-hot constraint for sizes $\frac12, 1$ and a two-hot constraint for size-$2$ ULDs.

The constraint in Equation~\ref{bay_not_overfull} can be expressed as an equality by introducing one slack bit per bay:
\begin{equation}
\forall j \quad \sum_{i=0}^{n-1}\frac{s_i x_{ij}}{2^{\delta_{s_i, 2}}} + c_{1j} = 1 \quad \text{where } c_{1j} \in \{0,1\},
\end{equation}
and so the penalty can be formulated as:
\begin{equation}
\hat{\mathcal{H}}_{\mathrm{Full}} = \sum_{j=0}^{L-1}\left[\sum_{i=0}^{n-1}\frac{s_i \hat x_{ij}}{2^{\delta_{s_i, 2}}} + \hat c_{1j} - 1\right]^2.
\end{equation}
Because $c_{1j}$ is binary, this penalty vanishes only for bay occupancies of $0$ or $1$. A valid half-full bay therefore has a minimum squared residual of $\frac14$, equal to that of an overfilled bay with occupancy $\frac32$. Half-full bays are valid configurations but are energetically disfavoured by this term.
Equation~\ref{size_2_together} can be cast as an equality by adding two slack bits per size-$2$ ULD:
\begin{equation}
    \forall i| s_i =2\quad \sum_{j=0}^{L-1} x_{ij} j (-1)^{j} + c_{2a,i} - c_{2b,i} = 0, \label{two_together}
\end{equation}
in which the difference of slack variables $c_{2a,i},c_{2b,i} \in \{0,1\}$ takes values in $\{-1,0,1\}$ and gives a penalty Hamiltonian of:
\begin{equation}
\hat{\mathcal{H}}_{\mathrm{Size2}} = \sum_{i:s_i=2}\left[ \sum_{j=0}^{L-1} \hat x_{ij} j (-1)^{j} + \hat c_{2a,i} - \hat c_{2b,i}\right]^2.
\end{equation}
Putting these terms together requires positive penalty multipliers $\lambda$ which must be set large enough that constraint violations are energetically unfavourable. The total problem Hamiltonian is then:
\begin{equation}
    \hat{\mathcal{H}}_{\mathrm{Total}} = \hat{\mathcal{H}}_{\mathrm{Objective}} +\lambda_{\mathrm{Full}}\hat{\mathcal{H}}_{\mathrm{Full}}
    +\lambda_{\mathrm{Hot}}\hat{\mathcal{H}}_{\mathrm{Hot}}
    +\lambda_{\mathrm{s2}}\hat{\mathcal{H}}_{\mathrm{Size2}}.
\end{equation}

The Hamiltonian consists of $nL$ core qubits. A ULD placed in a central bay position that exerts no moment contributes no term to the squared objective, leaving that variable uncoupled from the others. In this encoding, where each variable represents the occupancy of a single bay, such a central position exists only for odd bay lengths, so the objective Hamiltonian is generically dense but not fully connected.
Equation \ref{no_overplacing} fully connects all variables associated with a given ULD, Equation \ref{bay_not_overfull} fully connects all variables corresponding to a bay, alongside a single associated ancilla per bay, adding $L$ ancillae. Finally, Equation \ref{size_2_together} adds $2$ ancillae per size-$2$ ULD and fully connects each variable associated with a size-$2$ ULD to its corresponding ancillae. In total this results in a $(n+1)L+ 2n_2$ variable, or qubit, Hamiltonian, where $n_2$ is the number of size-$2$ ULDs, with a dense but not fully-connected graph structure.

\section{Reformulating for qubit-count efficiency}

On annealers such as those offered by D-Wave, success is mediated by several properties of the encoded problem. First, the probability of spurious errors is expected to increase with the number of physical qubits involved. Adding more qubits in the form of minor-embedding chains creates larger linked groups, which may freeze out earlier in the anneal~\cite{dwave_annealing_controls}.

Second, the dynamic range of a problem is important. On the D-Wave \texttt{Advantage\_system6} QPU used here, single-qubit biases have a dimensionless range of $[-4,4]$, while two-qubit Ising couplings have a standard range of $[-1,1]$ and an extended range of $[-2,1]$~\cite{dwave_general_solver_properties}. Within these ranges, DAC precision and finite-temperature effects place a practical floor on meaningful differences in the applied Hamiltonian~\cite{dwave_errors}. Therefore, when formulating a problem, care must be taken to ensure that the largest energy scales, typically set by penalty terms, do not render the smallest energy scales irrelevant.

\subsection{Phase 1}

The phase-1 objective contains only single-variable terms, but the squared constraints couple every pair of the $n$ ULD-selection variables. Any formulation-level reduction in logical connectivity or embedded physical-qubit count must therefore come from the constraints. One direction unexplored in this work is the effect of weight-constraint precision on performance.

\subsection{Phase 2}
The phase-2 problem as encoded in Section~\ref{sec:phase2-qubo-formulation} has several inefficiencies that can be improved by a formulation better suited to D-Wave hardware. To begin, we change the treatment of size-$2$ ULDs. By defining the size-$2$ ULD halves to be together by definition and tracking only the location of the front half of the ULD, we can reduce the number of qubits required to track the location of the ULD by $1$ and eliminate the contiguity constraint in Equation~\ref{two_together}, which incurs a high cost in dynamic range.

The objective function remains relatively unchanged, besides accounting for the new representation of the size-2 ULD as:

\begin{equation}
    \mathrm{Minimise} \quad \left| \sum_{i=0}^{n-1}\sum_{j=0}^{L-1 - \delta_{2,s_i}} m_ix_{ij} \left(j - \frac{L-1 }{2} + \frac{\delta_{2,s_i}}2 \right)   \right|.
\end{equation}
Equation \ref{two_together} can be eliminated, since the ULD halves may not be separate and the combination of this equation with Equation \ref{no_overplacing} can be replaced with a single term type enforcing a one-hot representation:
\begin{equation}
    \forall i \quad \sum_{j=0}^{L-1 - \delta_{2,s_i}} x_{ij} -1  = 0.
\end{equation}
Next, one must prohibit the overfilling of bays. Since size $1, 2$ ULDs can never share a position with another ULD of any size, we can make ancilla-free terms prohibiting this.
\begin{equation}
x_{ij}x_{i'j} = 0 \quad  \forall j, i \neq i'
 \text{  where  } s_i \in \{1,2\}, s_{i'} \in \left\{1,2,\frac12\right\},
\end{equation}
and also prohibit collisions with the rear half of a size-$2$ ULD:
\begin{equation}
    x_{ij}x_{i',j+1} = 0 \quad \forall i\neq i',\ s_i=2,\ 0\leq j\leq L-2-\delta_{2,s_{i'}},
\end{equation}
and finally, it remains to allow up to two size-$\frac12$ ULDs to occupy a single slot. Therefore:
\begin{equation}
    \forall j \quad \sum_{i\mid s_i=\frac12} x_{ij} \leq 2,
\end{equation}
in which we wish to allow the sum to take the values $\{0, 1 , 2\}$. A standard approach would entail adding ancillae that can take this set of values, therefore requiring two ancilla qubits per slot. However, it is possible to do better by exploiting the fact that the expression will be squared and therefore negative costs will be equivalent to positive.

Consider $K\in \left\{\frac12,\frac32\right\}$. Now
\begin{equation}
    \forall j \quad \sum_{i\mid s_i=\frac12} x_{ij} -K \in \left\{-\frac12, \frac12 \right\},
\end{equation}
for $\sum_{i\mid s_i=\frac12} x_{ij} \in\{0,1,2\}$ and an absolute value-minimising choice of $K$. Therefore, once squared, the minimum energy will correspond to valid states, with energies of $\frac14$. The next highest energy is $2.25$, corresponding to the case where three half-size ULDs are co-incident.

\subsubsection{QUBO formulation}
We simply square the objective function to obtain:
\begin{equation}
    \hat{\mathcal{H}}_\mathrm{Objective}=
    \left[ \sum_{i=0}^{n-1}\sum_{j=0}^{L-1- \delta_{2,s_i}} m_i\hat x_{ij} \left(j - \frac{L-1}{2} + \frac{\delta_{2,s_i}}{2}\right)  \right]^2.\label{reformulated_objective}
\end{equation}
Terms corresponding to variable pairs that cannot coexist in a feasible solution are removed from the expanded objective. These include different positions of the same ULD and prohibited front- or rear-position collisions between ULDs. Couplings between half-size ULDs that may legally share a bay are retained. Because the removed products are zero in every feasible allocation, this pruning reduces unnecessary connectivity without changing feasible configuration energies.
The one-hot terms are:
\begin{equation}
    \hat{\mathcal{H}}_{\mathrm{Hot}} = \frac12\sum_{i=0}^{n-1}\left[ \sum_{j=0}^{{L-1- \delta_{2,s_i}}} x_{ij} - 1 \right]^2,
\label{one_hot_reforulated_qubo}\end{equation}
The front-position collision terms for pairs involving a non-half-size ULD are:
\begin{equation}\label{front_collision_reformulated}
    \hat{\mathcal{H}}_{\mathrm{FC}} = \sum_j \sum_{\substack{i<i' \\ s_i\neq \frac12\ \text{ or }\ s_{i'}\neq \frac12}} \hat x_{ij}\hat x_{i'j}.
\end{equation}
Rear-position collisions involving size-$2$ ULDs are:
\begin{equation}\label{rear_collision_reformulated}
    \hat{\mathcal{H}}_{\mathrm{RC}} = \sum_{i\mid s_i=2}\sum_{i'\neq i}\sum_{j=0}^{L-2-\delta_{2,s_{i'}}} \hat x_{ij}\hat x_{i',j+1}.
\end{equation}
Finally, the half-size ULDs are constrained not to overfill a slot with:
\begin{equation}
    \hat{\mathcal{H}}_{\mathrm{Half}}= \frac12 \sum_{j=0}^{L-1} \left[\sum_{i|s_i=\frac12} \hat x_{ij} -\left(\frac12 + b_j\right)\right]^2 - \frac{L}{8},
\end{equation}
where $b_j \in \{0,1\}$ and the multiplication by $\frac12$ and subtraction of $\frac18$ normalise the term such that valid states have zero energy and two-body terms have magnitude $1$ to maintain similarity to other constraints. 
\subsubsection{Domain-wall encoding}\label{sec:domain_wall_encoding}

Domain wall encoding \cite{chancellor2019domain,berwald2023understanding, chen2021performance} is a method of encoding a discrete variable into binary variables similarly to that of one-hot encoding. While in a one-hot encoding the information carried by a binary variable is simply whether that discrete variable takes the specific value allocated by a given binary variable, domain wall variables carry more information, in that any given binary variable carries the information as to whether the state taken by the higher level discrete variable is to the `left' or `right' of the binary variable. Due to this denser encoding, it becomes possible to both enforce the encoding constraints and express problems depending on such discrete variables with greater efficiency in number of binary variables required and interactions present between domain-wall qubits. 

Constructing a domain-wall encoding for a problem consists of a number of steps, applied to the already-reformulated QUBO:
\begin{itemize}
    \item remove the one-hot constraints;
    \item choose end-point variables, accounting for possible constructive or destructive interference between the chain-fixing terms and the problem Hamiltonian;
    \item substitute domain-wall variables in place of the one-hot variables;
    \item add a constraint enforcing the one-domain-wall subspace.
\end{itemize}

\begin{figure*}[t]
    \centering
    \includegraphics{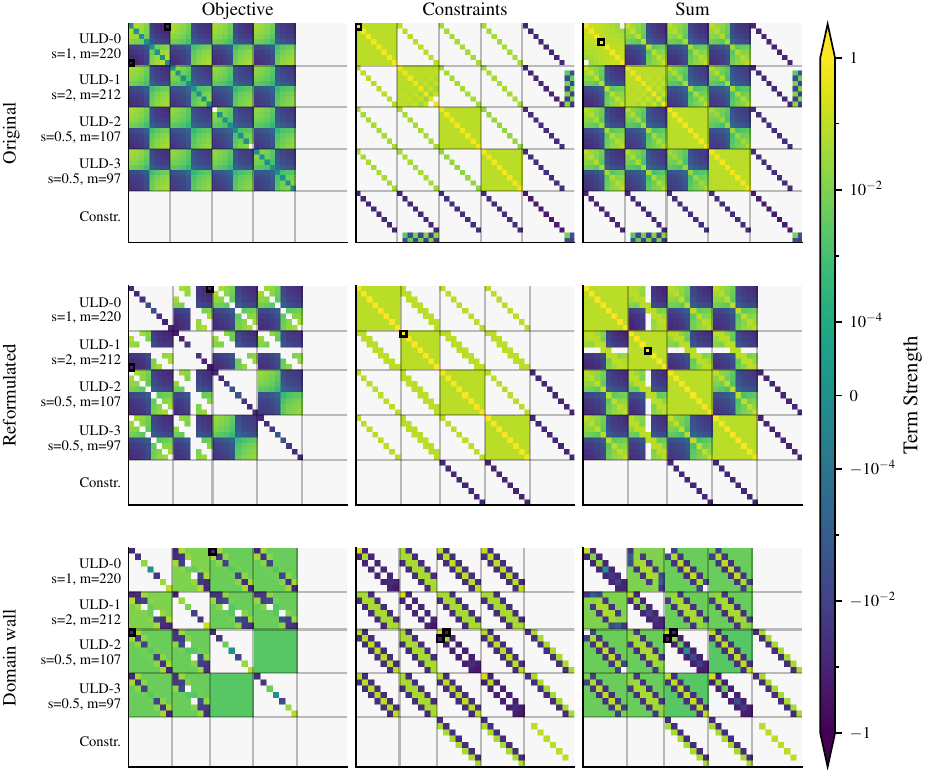}
    \caption{Representative phase-2 objective and constraint Ising matrices, and their combination, for three different software versions for $L = 8$. A symmetric log scale is used to display coupling coefficients over a wide range of orders of magnitude and with differing sign. A black square around an element indicates that this element limits the dynamic range of the problem alongside the smallest-magnitude element present. Diagonal elements contribute at one quarter of their magnitude when determining the limiting range because a greater range is available for single-qubit fields on a D-Wave device. Zero elements can be seen for the reformulated version for ULD-1, since no moment is applied to a ULD in the centre position. For odd $L$, this sparseness would also be apparent for size-1 ULDs in the reformulated and original software versions.}\label{fig:phase2_panel}
\end{figure*}

Using the objective function for the reformulated QUBO in Equation~\ref{reformulated_objective}, for each ULD, one can introduce two fixed virtual variables $y_{i0} = 0$ and $y_{i,L-\delta_{2,s_i}} = 1$, which pin the two ends of the domain-wall string, together with $L-1-\delta_{2,s_i}$ free binary variables $\{y_{ij}\}_{j=1}^{L-1-\delta_{2,s_i}}$, and for each of the original variables make the substitution
\begin{equation}
    x_{ij} = y_{ij+1} - y_{ij}.
\end{equation}
With bay-position indices increasing from left to right, this convention permits monotone strings of the form $00\ldots011\ldots1$ and forbids strings containing a $10$ transition.
We can enforce that the discrete variable takes a valid domain-wall state with the constraints:
\begin{equation}
    y_{ij}(y_{ij} - y_{ij+1}) = 0,
\end{equation}
which is true for configurations $00, 01, 11$ but not $10$, as required for a domain-wall encoding. Combining these terms yields a denser QUBO formulation of the problem, with Equations \ref{reformulated_objective}, \ref{front_collision_reformulated}, \ref{rear_collision_reformulated}, and the half-size bay-capacity term appearing identically with substituted variables, and a domain-wall penalty term:
\begin{equation}
    \hat{\mathcal{H}}_{\mathrm{DW}} = \sum_{i=0}^{n-1} \sum_{j=0}^{L-1-\delta_{2,s_i}} \hat{y}_{ij}(\hat{y}_{ij} - \hat{y}_{ij+1}).
\end{equation}
The total problem Hamiltonian is:
\begin{equation}
    \hat{\mathcal{H}}_{\mathrm{Total}} = \hat{\mathcal{H}}_{\mathrm{Objective}} +\lambda_{\mathrm{FC}}\hat{\mathcal{H}}_{\mathrm{FC}}
    +\lambda_{\mathrm{RC}}\hat{\mathcal{H}}_{\mathrm{RC}}
    +\lambda_{\mathrm{Half}}\hat{\mathcal{H}}_{\mathrm{Half}}
    +\lambda_{\mathrm{DW}}\hat{\mathcal{H}}_{\mathrm{DW}}.
\end{equation}
Representative objective, constraint, and combined Ising matrices for the original, reformulated, and domain-wall phase-2 encodings are shown in Figure~\ref{fig:phase2_panel} for a $4$-ULD instance with a size $L = 8$ cargo bay.

\subsubsection{Attraction between domain walls and anti-domain walls}

A complication that arises with the use of domain walls is that setting terms which cause domain walls to repel one another inadvertently causes domain walls (instances of $01$ in position-adjacent variables for a given ULD) to be attracted to anti-domain walls (instances of $10$ in position-adjacent variables for a given ULD). While each anti-domain wall is itself penalised by the single-domain-wall-enforcing constraint, care must be taken to set the ratio of these constraints such that the penalties do not subsidise invalid configurations.

Let $\lambda_\mathrm{C}$ denote the common cost associated with any collision. Consider a single position index $j$, of $n$ ULDs for which $d$ have a domain wall and $d^*$ have an anti-domain wall present. Each anti-domain wall incurs cost $\lambda_\mathrm{DW}$, with the cost contribution from the interactions between different ULDs being isomorphic to a $k=d+d^*$ anti-ferromagnet. The lowest-energy configuration occurs when domain walls and anti-domain walls are equal in number, resulting in an interaction energy of $-k\lambda_\mathrm{C}/2$. Including the anti-domain-wall penalties gives a total cost of
\begin{equation}
    \frac{k}{2}\left(\lambda_\mathrm{DW}-\lambda_\mathrm{C}\right),
\end{equation}
and therefore ensuring non-subsidised states requires $\lambda_\mathrm{DW}>\lambda_\mathrm{C}$.

The situation is complicated further by interactions between size-$2$ and half-size ULDs. A size-$2$ ULD in an anti-domain-wall configuration can interact attractively with two half-size ULDs in each of its two bays without violating the half-size bay-capacity constraint. The resulting contribution can therefore be $\lambda_\mathrm{DW}-4\lambda_\mathrm{C}$, for which penalisation would require $\lambda_\mathrm{DW}>4\lambda_\mathrm{C}$.

In the experiments, a single domain-wall multiplier is applied uniformly to all ULDs. Multipliers of $1$ and $4$ are applied to the independently normalised constraint QUBOs (Section~\ref{sec:constraint-setting}), resulting in $2{:}1$ and $8{:}1$ ratios of the per-violation energies. The former is sufficient to penalise the general interaction between domain walls and anti-domain walls, though not the size-$2$/half-size worst case. The latter results in a significant penalty even in that worst case. As shown in the results, the stronger ratio reduces invalid encodings at every preset penalty level but does not consistently improve overall feasibility, consistent with a trade-off between suppressing these failures and preserving dynamic range.

\section{Strategies for embedding}

D-Wave Advantage devices use the Pegasus topology. Although each qubit is connected to at most 15 others, the ideal Pegasus family has planar-grid-like treewidth scaling, with treewidth increasing asymptotically as the square root of the number of qubits---as is characteristic of a planar grid---despite the additional couplers and native small-scale non-planar subgraphs~\cite{boothby2019pegasus}.

Problem graphs which cannot be mapped directly to a Pegasus graph therefore require minor embedding, in which a logical variable is represented by a chain of physical qubits whose $Z$ observables are constrained to align. Treewidth is a relevant quantity here because a graph minor can never have a treewidth greater than that of its parent. Densely connected graphs will typically have treewidths that scale linearly in the number of vertices, meaning that the size of a Pegasus graph must scale as the square of the size of a dense problem asymptotically. An overhead in the number of physical qubits required to represent the logical variables and interactions is therefore unavoidable for densely connected problems, such as those generated through the use of quadratic constraints.

Minor embedding~\cite{choi2008minor, choi2011minor} is the problem of representing a target graph, describing the connectivity of a problem one wishes to solve, as a graph minor of a device graph describing the connectivity of physical qubits. For a problem graph $G=(V,E)$ and a hardware graph $H=(V_H,E_H)$, a minor embedding maps each vertex $v \in V$ to a connected sub-tree $T_v$ of vertices in $H$, such that if $(u,v)\in E$, then there exist vertices $u' \in T_u$ and $v' \in T_v$ with $(u',v')\in E_H$.

Thus, finding a minor embedding allows a limited-connectivity device to represent a logical problem graph that does not fit directly onto the hardware graph. The annealer then samples approximate low-energy states of this embedded Hamiltonian. If chains remain intact, these samples map directly back to the intended logical variables. In practice, finite chain strength, broken chains, finite precision, and control errors in the programmed Hamiltonian introduce additional failure modes. Logical samples are then recovered either by finding consensus via majority vote or by rejecting anneals in which chains are broken.

\subsection{\texorpdfstring{\texttt{minorminer} heuristic}{minorminer heuristic}}

Exact minor embedding is \textsc{np}-hard and becomes impractical for the dense graphs considered here. We therefore use two heuristic approaches to embed our problem graphs. The first applies the \texttt{minorminer} package based on work by Cai \etal~\cite{cai2014practical}, a powerful heuristic for sparse graphs that is typically less efficient for high-density graphs.

\texttt{minorminer} works by building up candidate sets of device vertices $v \in V_H$ for each vertex $g$ in a problem graph $G$, allowing vertices in $H$ to exist in vertex sets for multiple vertices in $G$. It then refines these by attempting to replace vertices that occur in multiple vertex sets, after connecting $G$, to find a valid embedding. For large and dense graphs, \texttt{minorminer} incurs a long runtime and often exerts more computational effort than would be needed to solve the problem itself. Therefore, alternative heuristics are necessary for embedding large, dense problem graphs.

\subsection{Clique initialised heuristic}\label{sec:clique-embedding}

Since the connectivity of problems addressed in this study is high, the runtime of \texttt{minorminer} becomes a serious bottleneck for the use of D-Wave annealers in a time-sensitive production setting. In a method also investigated by Zbinden \etal~\cite{zbinden2020embedding}, we first compute a clique embedding for a densely connected subset of logical variables, using the \texttt{busclique} module of \texttt{minorminer}, which extends the clique-embedding method of Boothby \etal~\cite{boothby2016fast} to the Pegasus topology. These chains are then passed to \texttt{minorminer} as fixed chains, so the remaining logical variables must be embedded around the pre-embedded clique. In phase 2, the fixed clique is formed from the placement variables, excluding one placement position for some ULDs in the original and reformulated encodings, and from the active domain-wall variables in the domain-wall encoding. Fixing these chains reduces the search space and embedding time, but it also removes the heuristic's ability to relocate the clique variables when placing the remaining variables. If no native clique embedding of the clique variables is available on the device, the attempt is recorded as unembeddable for this method. If the fixed-chain \texttt{minorminer} search does not return a valid embedding, a fallback procedure places all logical variables, rather than just the clique variables, in a single native clique embedding, without any further \texttt{minorminer} search. This fallback was required in just $967$ out of $156{,}000$ clique-embedded phase-2 rows. All of these occurred in the original and reformulated encodings, and the fallback produced an embedding in $893$ cases. These rows retain the clique-initialised label and are counted as successfully embedded. The fallback method was included to account for sporadic failure modes in which fixing initial clique cores resulted in unembeddable residual problems at small problem sizes.

\section{Strategies for constraint setting}\label{sec:constraint-setting}

The problem of finding penalty coefficients large enough that an annealer returns a sufficiently high fraction of valid states and small enough that the objective function one wishes to optimise is legible above the thermal noise floor of a device and the precision of digital-analogue converters used to apply problem Hamiltonians on a device is, in general, \textsc{np}-hard. However, practical heuristics can be used, of which we benchmark three types. On a D-Wave device, large bias ranges can cause smaller coefficients to become effectively negligible after scaling into the supported hardware ranges, so one must decide carefully on a hierarchy of energy scales~\cite{dwave_solver_parameters,dwave_general_solver_properties}: firstly to enforce minor embedded chains, secondly to enforce a problem's hard constraints, and, finally, to encode the fine-grained details of the objective function one wishes to minimise.

Before applying the penalty-setting methods we normalise the objective and each constraint type independently to a common scale, accounting for the greater programmable range of single-qubit fields. Domain wall multipliers are applied after this change.

\subsection{Preset}

$3$ different ratios are used for the ratio of the normalised constraint Hamiltonians to the objective function Hamiltonian with values $\{1,3,100\}$ named \mname{Preset low}, \mname{Preset medium}, and \mname{Preset high}, respectively. This gives a range between penalties being of equal importance to the objective function, to the penalties dominating the objective function beyond legibility under the minimum precision of digital analogue converters of the device. Such values allow us to compare the impact of penalties on the expected quality of feasible solutions, and the impact of the presence of the objective function on the probability of obtaining feasible solutions.

\subsection{Relaxation heuristic}\label{sec:relaxation-heuristic}

Following Alessandroni \etal~\cite{alessandroni2025alleviating}, we use a relaxation heuristic. Firstly, one finds a valid solution using the constructive method in Section~\ref{section_greedy_algo}. Then, in sequence, constraints are relaxed individually and a classical solver is used to find the best solution to this relaxed problem. After adding a margin $\delta$, the margin by which this unconstrained solution is better than a typical feasible solution provides a bound on how large the constraint must be to ensure that breaking the constraint is not energetically favourable relative to finding a typical valid assignment. This can be repeated for each constraint, allowing us to set each value such that the typical valid spectrum lies below that of invalid states.

The margin used in this work is $\delta = 200$ for phase 1 and  $\delta = 50$ for phase 2 determined by experimentation on trial instances. While the exact form of such a method provides theoretical guarantees that the minimum of the problem lies below any invalid solution, our implementation does not retain this guarantee, and it may in any case be of greater importance in exact optimisation contexts rather than the approximate optimisation context of this work.

In phase 2, a minimum value of $\delta = 50$ was also enforced after the penalties were converted to the normalised scale. Since the heuristic's penalties fell below this value in almost every case, the method returned a penalty of $50$ for $99.8\%$ of phase-2 relaxation-heuristic rows. The \mname{Relaxation heuristic} in phase 2 can therefore be interpreted as a fixed large penalty between \mname{Preset medium} and \mname{Preset high}.

\subsection{Minmax}

The Minmax method finds the largest common constraint multiplier $p$ that does not increase the largest effective Ising coefficient beyond that of the objective alone, the idea being that one might be able to set penalties to sufficiently high levels `for free' in certain cases where the encoding is well suited.

For Ising fields $h_i(p)$ and couplings $J_{ij}(p)$ defined by a problem's combined objective function and constraints, we define
\begin{equation}
M(p)=\max\left\{\max_i\frac{|h_i(p)|}{4},\ \max_{i<j}|J_{ij}(p)|\right\},
\end{equation}
to be the limiting coefficient of an Ising Hamiltonian for constraint multiplier $p$, where the factor of $4$ accounts for the greater programmable range of single-qubit fields.

One can then calculate $M(0)$ and use a binary search over $0\leq p\leq 2M(0)$ to find the largest value for which $M(p)\leq M(0)$, that is, the greatest value of $p$ where $M(p)$ is unaffected. 
The upper limit $2M(0)$ allows for destructive interference between penalty and objective terms: a penalty coefficient may cancel a range-limiting objective coefficient and reach the same magnitude with the opposite sign without increasing the effective range. The resulting multiplier is applied to every normalised constraint term, with the domain-wall term additionally scaled by the domain-wall multiplier. For some instances the search returned $p=0$, so no penalty was applied. This occurred in $2{,}400$ domain-wall and $2{,}004$ original-encoding rows.

If a penalty cannot be set appreciably large due to constructive interference with a term in the problem Hamiltonian, it may be of utility to prune a small number of terms such that the penalty can be applied at minimal impact to both the dynamic range and problem Hamiltonian, but this modification is not attempted in this work.

\section{Quantum solvers}\label{sec:quantum-annealing}

Each annealing call used $1000$ reads. Forward annealing used a $20\,\mu$s linear schedule from anneal fraction $0$ to $1$. Reverse annealing was warm-started from the corresponding greedy solution and used a fixed $100\,\mu$s schedule that reversed from $s=1$ to $s=0.35$ over $65\,\mu$s, paused for $20\,\mu$s, and then returned to $s=1$ over the final $15\,\mu$s \cite{dwave_annealing_controls,dwave_solver_parameters}.

\subsection{Annealing devices and settings}

The experiments reported here use \texttt{Advantage\_system6}, an Advantage performance-update D-Wave quantum processing unit with a \textit{Pegasus} $P16$ working graph. This device was previously named \texttt{Advantage\_system6.4}. D-Wave renamed it in May 2026, before this dataset was collected, without changing its working graph or anneal schedules~\cite{dwave_sapi_release_notes}. D-Wave reports this calibrated QPU as having $5612$ working qubits and $40088$ working couplers~\cite{dwave_per_qpu_solver_properties}. The standard coupler range is $[-1,1]$, with an extended range of $[-2,1]$, and single-qubit biases are available over $[-4,4]$~\cite{dwave_per_qpu_solver_properties,dwave_general_solver_properties}. On Advantage QPUs there is also a per-qubit coupling constraint in which the total programmed coupling incident on a qubit must remain within the reported per-qubit coupling range, which is $[-18,15]$ for \texttt{Advantage\_system6}~\cite{dwave_general_solver_properties}. The physical problem submitted for a row---the combined objective-and-penalty Hamiltonian together with the chain-strength couplings holding the minor-embedding chains---is automatically scaled to fit within the single-qubit bias and extended coupler ranges while respecting the per-qubit coupling constraint~\cite{dwave_solver_parameters}. Coupler values smaller than the discretisation interval of the DACs used by D-Wave hardware may not be accurately represented~\cite{dwave_solver_parameters} and may be indistinguishable from zero.

QUBOs were embedded onto the target working graph using the precomputed embedding assigned to that run by the corresponding embedding method. No explicit chain strength was passed, therefore embedded QUBOs used a default \texttt{uniform\_torque\_compensation} rule, which scales chain strength from the problem connectivity and the root-mean-square quadratic coupling strength~\cite{dwave_ocean_embed_qubo,dwave_ocean_uniform_torque_compensation}. Erroneously, the rule was evaluated on the QUBO rather than Ising formulation, whose couplings are a quarter as large. Therefore, the applied chain strength is four times that expected by the uniform torque compensation rule. Because these chain couplings are included in the submitted physical QUBO, they also consume part of the available programmable dynamic range. Larger chain strengths can improve chain integrity, but reduce the scale at which the logical objective and constraint terms are represented on hardware. Unembedding used a majority-vote chain-break rule.

\section{Classical solvers}

Classical methods in this study serve two roles. Firstly, greedy solvers provide a benchmark for the performance obtainable with minimal classical effort. Secondly, exact or high-effort classical solvers provide a benchmark against which quantum approaches can be compared.

\subsection{Greedy \& constructive solvers}\label{section_greedy_algo}

Greedy algorithms take locally optimal decisions and quickly arrive at a solution only considering a single decision at a time. The purpose of the greedy and constructive solvers in this work is to simply provide a valid solution from which we may warm start the annealer for reverse annealing and as a point of comparison for a solution for which minimal computational effort has been exerted.

\subsubsection{Phase 1}

To greedily solve the knapsack-like problem of aircraft container selection, we sort the ULDs by density. A simple decision rule is applied to determine if a ULD is accepted. For ULD $i$ under consideration and a set of already-accepted ULDs $S$, the ULD is accepted if the weight and size limits are not exceeded after its inclusion, that is, if
\begin{equation}
\left(\sum_{j\in S} s_j + s_i \le L\right)\ \land\ \left(\sum_{j\in S} m_j + m_i \le W\right).
\end{equation}
This gives a simple feasible baseline, requiring minimal classical compute.

\subsubsection{Phase 2}

Given the selected ULD set, we assign bays using a rule-based constructive heuristic. ULDs are processed in descending density. For each size class (\textonehalf, 1, 2) we maintain the list of legal slots; at each step we choose between the first and last slot of the corresponding list according to a Thue–Morse alternation (011010…); size-\textonehalf\, items preferentially complete a half-filled bay. This interleaves placements between front and rear and keeps left/right counts roughly even. The heuristic does \emph{not} evaluate the centre-of-gravity (CoG) objective during placement and therefore is not greedy in the sense of making locally optimal choices.

\subsection{Pyomo \& SCIP solver}

To obtain classical reference solutions for the phase-1 and phase-2 problems, we formulate them in Pyomo \cite{hart2011pyomo} as a mixed integer linear program for phase 1 and a mixed integer quadratic program, with a squared rather than absolute-valued objective, for phase 2. This is then solved by SCIP \cite{BolusaniEtal2024OO} using default branch-and-bound settings. We used a main-run Pyomo/SCIP time limit of $1100$~s and retained the best incumbent solution when this limit was reached.

\section{Experiment design}
\begin{table*}
    \centering
    \footnotesize
    \begin{tabularx}{\textwidth}{l X X}
        \hline
        Parameter & Values & Description \\
        \hline
        Loading bay length (Phase 1) & $\{3,\ldots,45\}$ & Size of loading bay \\
        Loading bay length (Phase 2) & $\{3,\ldots,15\}$ & Size of loading bay \\
        Number of ULDs ($n$) & $4L$ & ULDs to be loaded in phase 1 \\
        Solver classes & \{\mname{Quantum}, \mname{Classical}\} & Solver category \\
        Solver variants (quantum) & \{\mname{Annealing}, \mname{Reverse Annealing}\} & Quantum solver implementations \\
        Solver variants (classical) & \{\mname{Greedy}, \mname{Pyomo}\} & Classical solver implementations \\
        Quantum hardware & \{\texttt{Advantage\_system6}\} & QPU analysed in this paper \\
        Quantum encoding methods (Phase 1) & \{\mname{Original}\} & Method of encoding problem to QUBO \\
        Quantum encoding methods (Phase 2) & \{\mname{Original}, \mname{Reformulated}, \mname{Domain-wall}\} & Method of encoding problem to QUBO \\
        Penalty coefficients (Phase 1) & \{\mname{Preset low}, \mname{Preset medium}, \mname{Preset high}, \mname{Relaxation Heuristic}\} & Constraint penalty setting methods \\
        Penalty coefficients (Phase 2) & \{\mname{Preset low}, \mname{Preset medium}, \mname{Preset high}, \mname{Relaxation Heuristic}, \mname{Minmax}\} & Constraint penalty setting methods \\
        Embedding method (Phase 1) & \{\mname{Heuristic}\} & Embedding strategies \\
        Embedding method (Phase 2) & \{\mname{Heuristic}, \mname{Clique-initialised heuristic}\} & Embedding strategies \\
        Embedding repetitions & 3 & Repetitions of embedding algorithm\\
        Problem instances ($l$) & 100 & Initial number of randomly generated problem instances per value of length $L$ \\
        Domain-wall multiplier (Phase 2) & $\{1, 4\}$ & Weight on the normalised domain-wall constraint (effective $\lambda_\mathrm{DW}{:}\lambda_\mathrm{C}$ of $2{:}1$ and $8{:}1$)\\
        \hline
    \end{tabularx}
    \caption{Experimental parameters swept in the study. Each row lists a factor, the values it takes, and its role. Phases 1 and 2 were run over the bay-length ranges shown, with the number of candidate ULDs scaling as $n=4L$. Factors were crossed only where they apply: the encoding, penalty-setting, and embedding factors are specific to the quantum solver class, and the domain-wall multiplier applies only to the domain-wall encoding. The classical \mname{Pyomo} baseline was evaluated for both the original and reformulated phase-2 formulations.}
    \label{tab:parameters}
\end{table*}

This study follows a preregistered design. Before data collection, the conditions and parameters for the main run were deposited with the OSF registry~\cite{headley_gross_chancellor_babel_sinno_georgopoulos_2025} and are summarised in Table~\ref{tab:parameters}.

The complete dataset is openly available on Zenodo~\cite{ecs_si_dataset}. It comprises $842{,}900$ problem-instance records collected on two D-Wave quantum processing units, \texttt{Advantage\_system6} and \texttt{Advantage2\_system1}. Each quantum condition was run on both devices using the same problem instances. The classical rows are independent of the device and are shared between them. This work covers only the \texttt{Advantage\_system6} runs, comprising $427{,}700$ records made up of all classical rows together with the quantum rows run on that device. The remaining $415{,}200$ records, $103{,}200$ in phase 1 and $312{,}000$ in phase 2, are quantum rows from \texttt{Advantage2\_system1}. These are not analysed here and are left for further studies of the dataset.

\subsection{Phase 1 instance generation}
For each integer bay length $L\in\{3,\ldots,45\}$, we generated $100$ random ULD sets with $n=4L$ candidate ULDs. Each seed was assigned $2$ classical and $24$ quantum conditions as specified in Table~\ref{tab:parameters}. This instance generating procedure gives $111{,}800$ phase-1 problem instance records, all of which are present in the analysis database, each describing the combination of a problem instance alongside a set of experimental conditions.

\subsection{Phase 2 construction}
For phase 1 rows with $L\leq 15$, each ULD set returned by the phase-1 \texttt{pyomo} solver was used to seed the corresponding phase-2 instance. Each seed was expanded into $3$ classical rows and $240$ quantum rows. All $1{,}300$ eligible seeds were included, producing $315{,}900$ phase-2 rows.

\subsection{Recorded outcomes}
Each problem-condition pair was stored as a single JSON record. The fields retained depended on the solver and phase:
\begin{itemize}
    \item \emph{Instance:} the generated ULD set, with per-ULD masses and sizes;
    \item \emph{Solver condition:} metadata identifying the solver and its settings;
    \item \emph{Classical solving:} feasibility, runtime, and solution assignments, together with the ULDs carried forward to phase 2;
    \item \emph{Penalty setting:} the penalty coefficients and their calculation time;
    \item \emph{Embedding:} the embedding, its computation time, and the embedding-repetition index;
    \item \emph{Annealing:} the raw annealing results.
\end{itemize}

\subsection{Experimental pipeline}
Execution was organised as a staged HPC workflow with one JSON record maintained for each problem-condition pair. For each phase, problem evaluations were first generated and then processed through classical solving, penalty selection, and embedding. Phase-2 evaluations were constructed only after the eligible phase-1 \texttt{pyomo} seeds had been identified, and these evaluations then passed through the same preprocessing stages.

Each solver call was subject to an internal time limit of $1100$ seconds and a hard Slurm process limit of $35$ minutes ($45$ minutes for embedding) which was never enforced as all processes terminated on time. Processes that failed were resubmitted up to two times per stage, with all processes successfully terminating within these attempts. A common reason for failure tended to be when many processes simultaneously required access to shared resources such as a graph cache. Annealing was executed sequentially in a separate process, collecting results for rows with available penalty coefficients and embeddings. Any annealing call that raised an error was attempted up to three times, $5$~s apart.

\section{Phase 1 results}

We organise the phase 1 results around three questions: embeddability, feasibility, and solution quality.

\subsection{Embeddability}\label{sec:phase1-embeddability}

\begin{figure*}[t]
  \centering
  \includegraphics{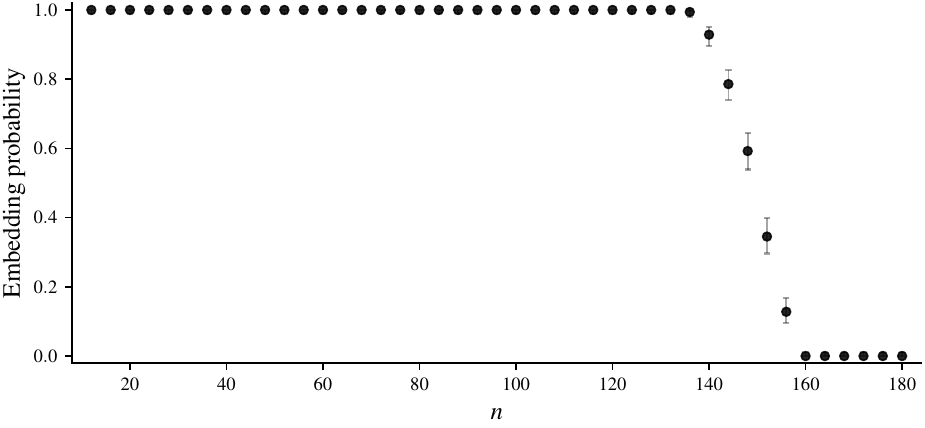}
  \caption{Phase-1 embeddability by problem size. Since annealing method does not affect the logical problem graph, forward- and reverse-annealing rows are pooled. Points show empirical embedding probability across rows by number of ULDs $n$, with 95\% row-level Wilson confidence intervals. Only instances $0$--$13$ are included.}
  \label{fig:phase1_embeddability_uncertainty}
\end{figure*}

In phase 1, embeddability exhibits a sharp transition from embeddable to unembeddable as the number of logical variables increases. Since the annealing method does not affect the logical problem graph, forward- and reverse-annealing rows are pooled. Figure~\ref{fig:phase1_embeddability_uncertainty} summarises this behaviour as a function of the number of ULDs $(n)$. Empirically, embedding probability remains essentially certain up to $n=136$, crosses $50\%$ between $n=148$ ($59\%$) and $n=152$ ($35\%$), falls to $13\%$ at $n=156$, and no successful embeddings are observed from $n=160$ onwards. These figures use instances $0$--$13$ only (336 rows per $n$).

After a QPU outage in August 2026, we reset incomplete rows from the embedding stage, including rows for which a successful embedding existed but annealing had failed. For the previously embedded rows in instances ($14$--$99$), a second successful embedding was required before annealing could complete, reducing the observed embedding success rate. This affects rates close to the transition region of $n=136$--$160$. To ensure valid conclusions, we omitted those problem instances in the analysis of embedding success. This issue results in less available data for phase 1, with downstream results conditional on successful embedding and, for solution quality, feasible sampling. The issue has no impact on phase 2 investigations.

The soft boundary separating embeddability reflects the time budget available to the embedding script as well as the graph properties. An independent investigation of time allowance for the embedding script revealed that a greater budget would move the transition to the right, resulting in a harder transition based on the underlying theoretical embeddability of the graph, apparently at $n \approx 160$.

\subsection{Feasibility}

\begin{figure*}[t]
  \centering
  \includegraphics{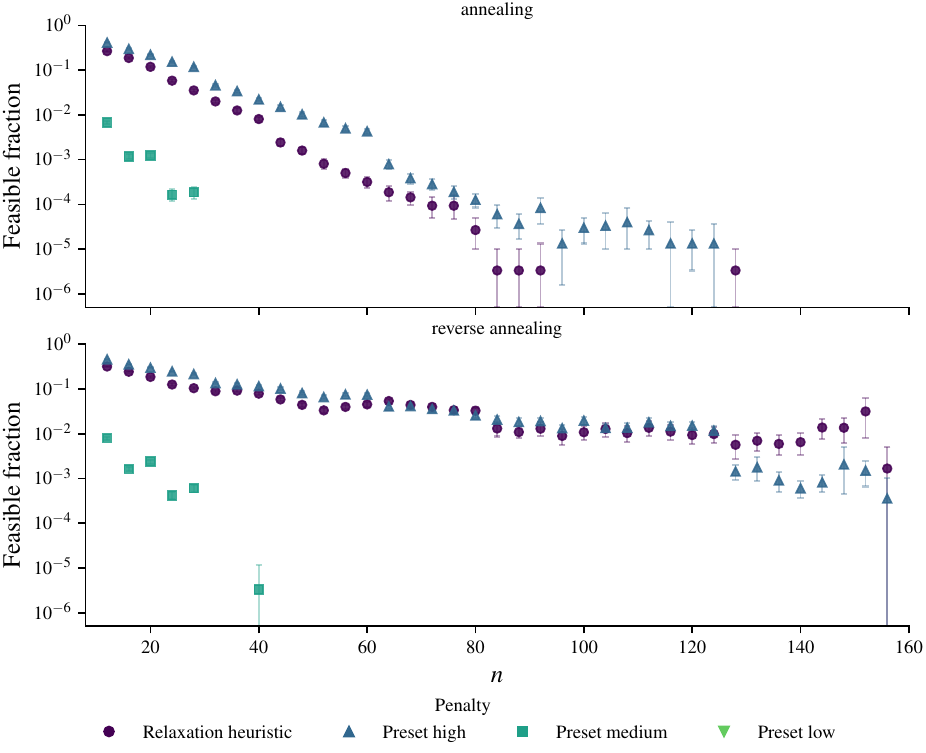}
  \caption{Phase-1 feasibility for annealing and reverse annealing. Panels separate solver method. Colours and markers encode penalty method. Points show empirical mean feasible fraction across rows by $n$ on a logarithmic y-axis, with 95\% row-level bootstrap confidence intervals. No feasible solutions are obtained for preset low.}
  \label{fig:phase1_feasibility_combined}
\end{figure*}

Figure~\ref{fig:phase1_feasibility_combined} summarises the feasible fraction returned in phase 1 for annealing and reverse annealing, with colour and shape indicating penalty method. Feasibility generally decreases by several orders of magnitude as the number of variables increases. Because the feasible region of the problem is an exponentially shrinking fraction of the solution space as $n$ grows, some decline in feasible fraction is expected, and the relevant question is how quickly each method's feasible fraction falls relative to the baseline attained by random guessing. Groups with a mean of zero are omitted from the log plot. Lower penalties generally produce lower feasible fractions, while reverse annealing generally retains higher feasible fractions than forward annealing at larger $n$.

Forward annealing produces essentially no feasible samples after $n = 124$, whereas reverse annealing using the relaxation heuristic penalty method still returns feasible solutions up to the largest embedded problems. Visual artefacts on the figure are largely due to step increases in the number of slack variables and the associated effects on the dynamic range. The size slack register gains a bit at $n=16$, $32$, $64$ and $128$, and the mass slack register at $n=24$, $44$ and $84$. Each bit added increases the dynamic range required by the penalty term and therefore competes with other terms for device legibility.

Reverse annealing feasibility was the least reproducible quantity across the experiments. An earlier run of the same experiment with different instances, on the same QPU, produced similar forward annealing feasibility, but gave noticeably higher rates of reverse-annealing feasibility ($\approx 3$--$7\times$ higher for $128\leq n\leq140$). Such changes may reflect changes in device function over time, although differences between instances may also contribute. At the median across sizes, rows re-embedded after the reset and annealed in September have about half the reverse-annealing feasible fraction of rows of the same size annealed in August for the preset high and relaxation heuristic penalties.

\subsection{Solution quality}

\begin{figure*}[t]
  \centering
  \includegraphics{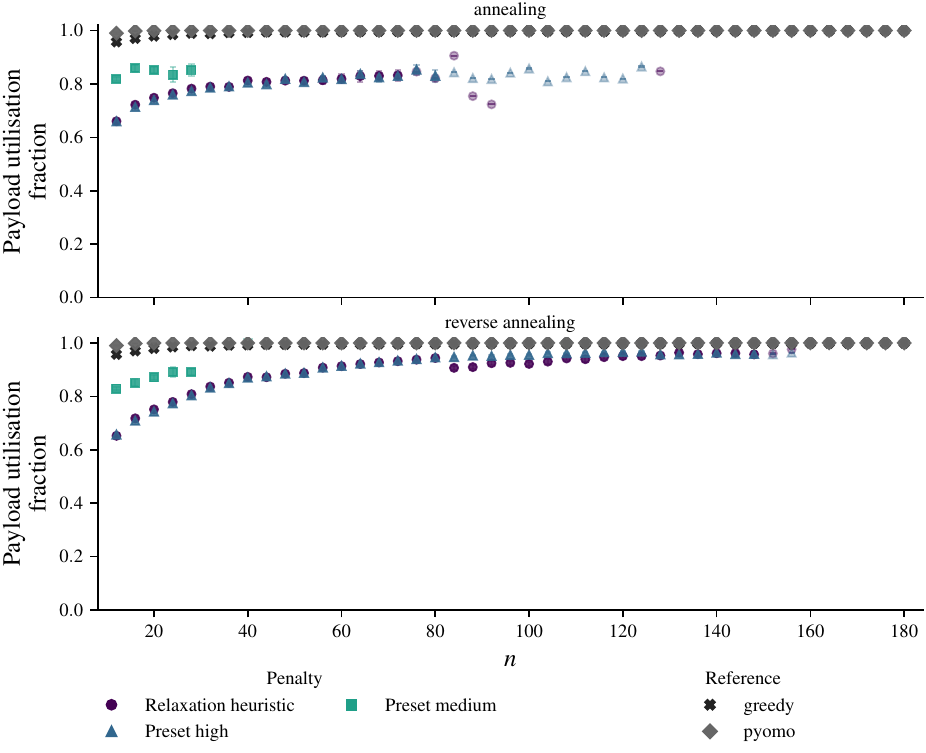}
  \caption{Phase-1 mean payload mass utilisation conditional on feasibility. For quantum rows, utilisation is averaged over the feasible reads in each row. Quantum rows with no feasible samples are omitted. Subplots separate data by solver method. Colours encode penalty method for the quantum runs, while `greedy' and `pyomo' appear as classical reference series to which penalty methods do not apply. Points show empirical mean payload utilisation fraction across rows by $n$ with 95\% row-level bootstrap confidence intervals. Quantum groups containing fewer than $20$ rows are drawn with lowered opacity and without intervals.}
  \label{fig:phase1_cost}
\end{figure*}

Figure~\ref{fig:phase1_cost} presents average payload utilisation in phase 1 across solver and penalty methods, conditional on a feasible solution having been found. Quantum rows with no feasible sample are excluded, so data availability falls sharply as feasibility declines.
Phase 1 is an easy problem for classical solvers to find approximate solutions to, as discussed in Section~\ref{sec:phase1-hardness}, and as such the \mname{Greedy} and \mname{Pyomo} solvers return payload utilisations consistently close to capacity. Among the retained quantum rows, the preset medium penalty method returns higher mean utilisation than the higher penalties at the small sizes where it returns feasible samples at all. This conditional improvement comes at the cost of a much lower feasible fraction, as shown in Figure~\ref{fig:phase1_feasibility_combined}, highlighting the need for consideration of the tradeoff between the number of samples collected and the penalties---and therefore fraction of feasible samples returned---with the extreme value statistics of the sample generating process determining the optimal tradeoff.
Utilisation otherwise varies smoothly with $n$. The one visible step change, which occurs for reverse annealing with the relaxation heuristic for $n=84$, results from the mass slack register gaining a bit.

\section{Phase 2 results}

Phase 2 constructs problems using phase 1 pyomo results and generates a larger combination of conditions, including the introduction of additional encoding schemes, resulting in significantly more comparisons that can be made of the data. This section aims to present a cross section of qualitative and quantitative results and present the broad trends in the dataset.

\subsection{Embeddability}

\begin{figure*}[t]
  \centering
  \includegraphics{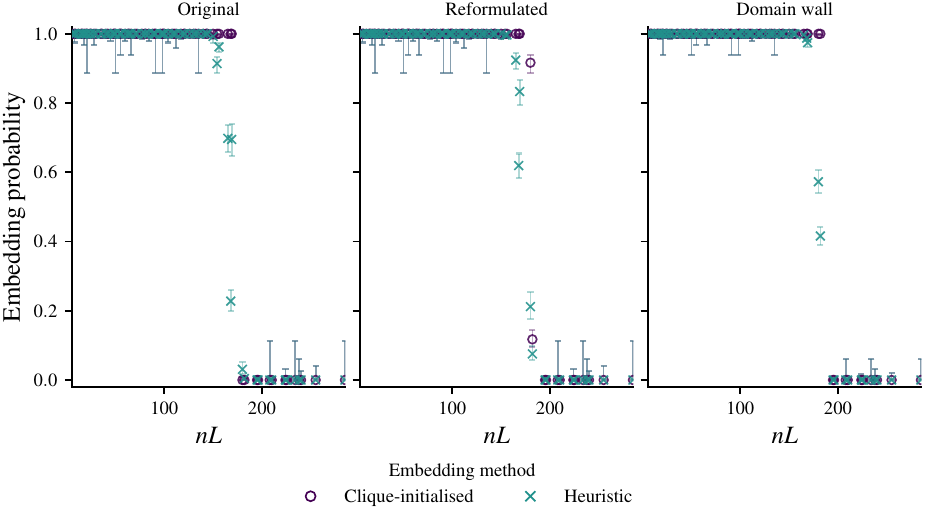}
  \caption{Phase-2 embeddability and problem size. Forward- and reverse-annealing rows are pooled. Panels separate software versions. Points show empirical embedding probability across rows at each observed value of $nL$. Bars show 95\% row-level Wilson confidence intervals. Intervals are omitted for groups containing fewer than $20$ rows to reduce visual clutter. Marker shape describes embedding method. The domain-wall formulation remains above $50\%$ embedding success to slightly larger $nL$ than the original and reformulated encodings, and clique-initialised embedding generally increases success probabilities near the size limit. All series exhibit a sharp drop-off in embedding probability when $nL$, a proxy for the size of the dense logical-variable core, approaches the device's maximum native-clique scale of around 180 variables.}
  \label{fig:phase2_embeddability}
\end{figure*}

Phase 2 embeddability is compared for two additional reformulations and an additional embedding method in the clique embedding method. Figure~\ref{fig:phase2_embeddability} shows the fraction of rows which successfully embed as a function of the formulation-independent problem size measure $nL$. Since annealing method does not affect the logical problem graph, forward- and reverse-annealing rows are pooled. Across versions, clique fixing remains reliably embeddable at larger problem sizes than purely heuristic embedding, due to the rising computational cost of constructing large embeddings heuristically in the problem size. While the clique method provides embeddings at larger problem sizes, the heuristic method frequently provided more performant embeddings, evidenced in the subsequent sections.

The domain-wall formulation with clique fixing remains above $50\%$ embedding probability through $nL=182$, compared with $nL=180$ for the reformulated encoding and $nL=169$ for the original encoding under the same embedding strategy. At and after $nL=195$, no embedding method succeeds. Embedding-attempt durations are shown in \ref{app:embedding-time}. The clique embedding strategy exhibits a far sharper drop-off in success probability around the device's largest embeddable clique, and has no time-limit effect, since every clique-initialised attempt finished within $389.1$~s, well inside the $1100$~s \texttt{minorminer} time limit. Heuristic embeddings likely have a softer transition depending on the chosen time limit as in phase 1.

\subsection{Feasibility}

In phase 2 there are more ways for a sample to be infeasible, besides chain breaks, which are infrequent and considered separately in \ref{app:broken-chains}. Firstly, a sample must be a valid one-hot or domain wall codeword. Given the variable encoding constraints are satisfied, the valid variable allocations must then satisfy collision and half-size ULD capacity constraints. 
We refer to these failed samples as invalid-encoding and placement-constraint failures, respectively. 

\begin{figure*}[t]
  \centering
  \includegraphics{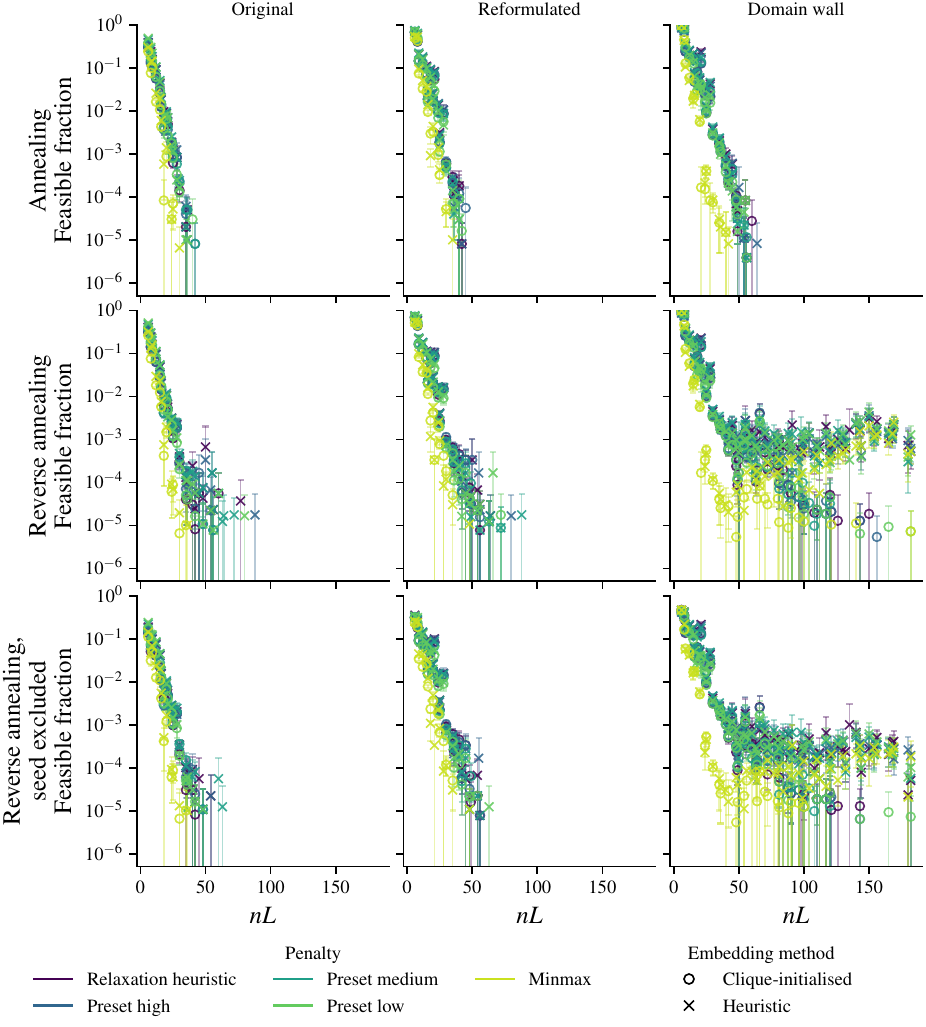}
  \caption{Phase-2 feasibility for annealing and reverse annealing. Points show empirical mean feasible fraction across rows at each observed value of $nL$ for each penalty and embedding-method combination, with 95\% row-level bootstrap confidence intervals. Columns split by software version and rows split by solver method. The bottom row shows feasible rates for reverse annealing, excluding reads matching the seed's decision variables.}
  \label{fig:phase2_feasibility}
\end{figure*}

Figure~\ref{fig:phase2_feasibility} presents the fraction of results returned by the annealer that satisfy problem constraints for pooled rows of given conditions. Across panels, the choice of penalty method has a comparatively modest effect on feasibility in comparison to instance size, as viewed on logarithmic axes. The method \mname{Minmax}, which applies the weakest penalties, typically yields the lowest feasible fraction. The \mname{Relaxation heuristic}, which in phase 2 is effectively a fixed penalty of $50$ (Section~\ref{sec:relaxation-heuristic}), gives feasible fractions close to those of the preset methods. The domain-wall formulation generally attains the highest feasible fraction, while the original formulation is usually the least feasible. Reverse annealing also produces higher feasible fractions than forward annealing across most settings. At large $nL$, much of this phase-2 advantage appears to come from the QPU returning its warm-start seed. For heuristic-embedded domain-wall reverse-annealing rows where $40 \leq nL <60$ in which at least one feasible sample is present, the greedy seed is the only feasible solution returned in $19\%$ of cases, rising to $56\%$ for $nL > 100$ (\ref{app:seed-retention}). This is far less common in phase 1, since the distance between feasible states is far lower---one chain must be flipped to transit feasible logical allocations in phase 1, whereas such a flip in phase 2 only results in another logically valid state for some choices of domain-wall chain flips.

A further pattern is the divergence between heuristic and clique-initialised embeddings for larger domain-wall instances under reverse annealing. After an initial rapid decline, the feasible fraction levels off near $10^{-3}$ and then rises slightly for larger instances. Clique embedded instances, on the other hand, continue their decline despite using fewer physical qubits.

We expect this divergence occurs due to structural factors in the embeddings. Notable properties of the clique vs heuristic embeddings are the mean and variance in chain length. By construction, clique embedded problems will have low variance in their chain lengths, as opposed to higher variance in the heuristically embedded problems. Therefore, heuristically embedded problems may have chains which can freeze out earlier in the anneal, whereas clique embedded variables may be more likely to remain dynamic later in the anneal.

\begin{figure*}[t]
  \centering
  \includegraphics{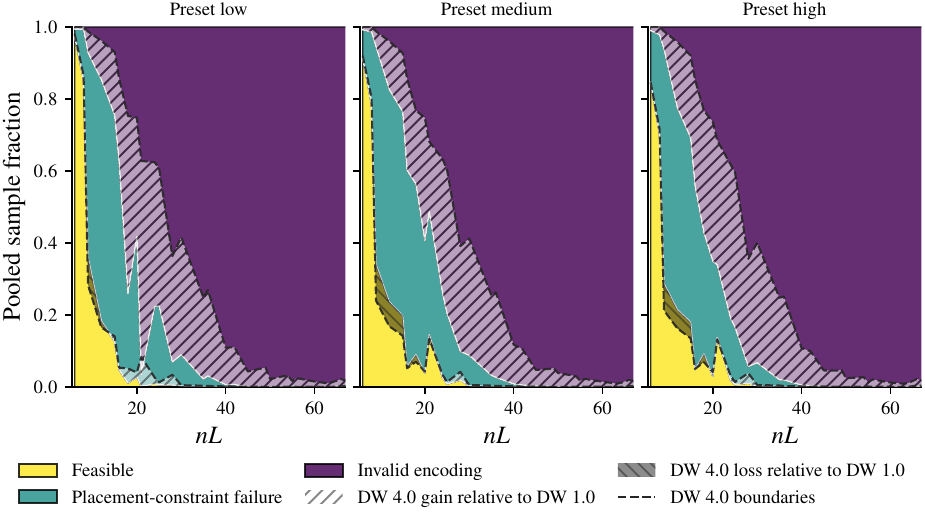}
  \caption{Domain-wall sample-outcome composition by problem size for successfully embedded clique-initialised rows under the three preset penalty schedules. The stacked baseline shows the pooled fraction of feasible samples, placement-constraint failures, and invalid-encoding failures at each observed value of $nL$ for domain-wall multiplier $1.0$ (effective $2{:}1$). Dashed boundaries and coloured overlays show the change at multiplier $4.0$ (effective $8{:}1$): light hatched regions indicate gains and dark hatched regions indicate losses relative to the $1.0$ baseline. Annealing and reverse annealing are pooled because their error profiles are nearly indistinguishable in this setting.}
  \label{fig:phase2_dw_ratio_error_breakdown}
\end{figure*}

To examine the domain-wall multiplier introduced in Section~\ref{sec:domain_wall_encoding}, Figure~\ref{fig:phase2_dw_ratio_error_breakdown} decomposes the results from domain-wall-encoded problems into categories based on feasibility and reason for infeasibility if not feasible.

The comparison is restricted to successfully embedded clique-initialised rows, as this method has higher embedding success rates at large $nL$. Annealing and reverse annealing are pooled in the interest of increasing the sample size, with no qualitatively distinct behaviour occurring between these series. Increasing the domain-wall multiplier from $1.0$ to $4.0$ (effective $2{:}1$ to $8{:}1$) shifts probability mass away from invalid-encoding failures as expected. Almost all of this probability mass resurfaces as a placement-constraint failure, so the change does not translate consistently into a higher feasible fraction. In particular, the feasible fraction pooled over each size range falls by $0.01$ to $0.03$ for $nL\leq20$ and rises by $0.003$ to $0.004$ for $21\leq nL\leq50$, depending on the penalty schedule. This is likely due to reduced device legibility of collision constraints.

This effect is consistent with a dynamic-range trade-off decreasing the probability that collision constraints will also be satisfied, and suggests that constraint setting should not focus overly on strict correctness but instead on maximising the legibility of all constraints.

\subsection{Solution quality}

\begin{figure*}[tp]
    \centering
  \includegraphics{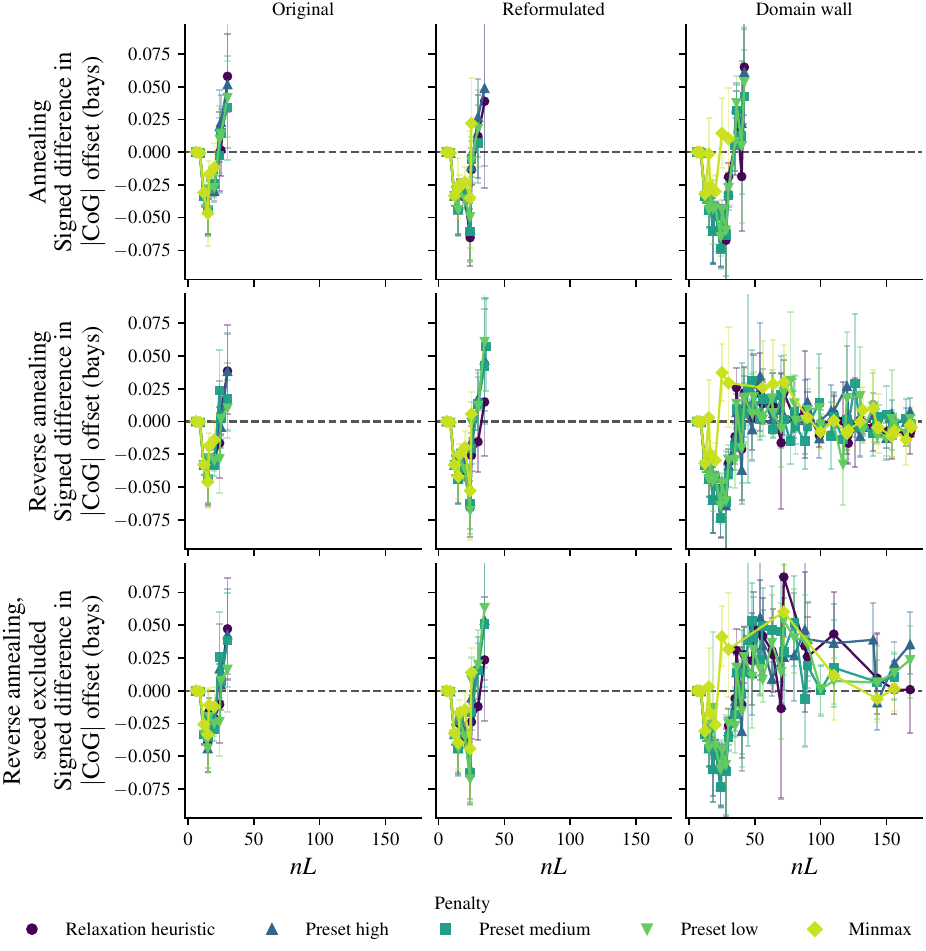}
  \caption{Phase-2 mean signed difference in absolute centre-of-gravity offset $|\mathrm{CoG}|$ relative to a greedy benchmark for heuristic-embedding quantum runs, measured in bay units. Panels are split by solver method vertically and software version horizontally. Colour and marker encode penalty method. Rows without a successful embedding or a feasible anneal are excluded. The remaining rows are grouped by solver method, software version, penalty method, and observed value of $nL$. Groups containing fewer than $20$ rows are omitted to avoid presenting summary statistics based on very sparse groups. Each point shows the mean, within one retained group, of the difference between the $|\mathrm{CoG}|$ of the best feasible sample reported for each row and that of the corresponding greedy benchmark solution. Error bars show 95\% row-level bootstrap confidence intervals on the group mean. To prevent a small number of extreme intervals from determining the scale, the shared y-axis is symmetric about zero and contains at least 98\% of the confidence-interval endpoints. Values beyond this range are truncated at the plot boundary. The bottom row shows reverse annealing solution quality when the initial seed is excluded from the feasible samples.}
  \label{fig:phase2_cost}
\end{figure*}

The objective in phase 2 is the square moment applied to the aircraft by the cargo configuration, $(M\cdot\mathrm{CoG})^2$, where $M$ denotes the total cargo mass and $\mathrm{CoG}$ gives the offset of the centre of gravity from the hold centre, measured in bays. Solution quality is expressed as the absolute offset $|\mathrm{CoG}| = \sqrt{(M\cdot\mathrm{CoG})^2}/M$. This has a direct physical interpretation and, unlike the square moment, does not scale with the square of the total mass, preventing the largest instances from dominating the averages. Figure~\ref{fig:phase2_cost} presents the difference relative to a \texttt{greedy} baseline for heuristic-embedding quantum runs. Clique embedding results are qualitatively similar with, however, sparser availability of feasible solutions at large problem sizes---for domain-wall reverse annealing at $nL>100$, only $50$ of the $11{,}160$ successfully embedded clique-initialised rows have a feasible sample, compared with $2{,}996$ of the $10{,}554$ heuristic-embedding rows.

The story for standard annealing is one of modest initial outperformance over baseline for small instances, followed by a deterioration of quality as the number of feasible anneals from which a best value can be selected becomes sparse. The initial outperformance holds for all three encodings for $nL\leq20$, where the best feasible improves performance by $0.020$ to $0.024$ bays on average, about a quarter of the mean greedy offset of $0.085$ bays. The improvement over the greedy method increases with $nL$ before collapsing and is largest for the domain wall and reformulated methods. Peak outperformance reaches $0.068$ and $0.056$ bays for domain wall and reformulated versions respectively at $nL = 24$, in comparison to $0.045$ bays, in the range $nL = 15-18$ for the original encoding.

Beyond this, the original encoding falls behind the greedy method soonest, from $nL=24$, compared with $nL=28$ for the reformulated encoding and $nL=35$ for the domain-wall encoding. Averaged over $nL\leq30$, all three encodings remain ahead of greedy, but the original encoding by only $0.013$ bays, compared with $0.021$ and $0.029$ bays for the reformulated and domain-wall encodings.

For reverse annealing, a difference of zero almost always results from a sample being identical to the seed. For heuristic-embedded domain wall reverse annealing with $nL > 60$, $66\%$ to $72\%$ of rows with feasible samples have a best cost equal to the seed's, with $17$ to $21\%$ improving on it and the remaining $11$ to $14\%$ reporting a worse sample. Because the worse samples deviate further from the seed than the improved ones, by $0.093$ against $0.051$ bays on average, the expected best sample is still slightly worse than the seed, by $0.001$ to $0.005$ bays depending on the penalty method.

The performance gap between methods is partly due to the reverse annealing method returning its initialised seed. For $100<nL\leq150$, the clique initialised embeddings for domain wall encodings have shorter and more uniform chains compared with heuristic embeddings, despite lower feasibility for reverse annealing. This could be explained by the shorter chain lengths resulting in a greater likelihood that the reverse annealing method escapes the attractor of its initial state---becoming frozen later in the anneal and therefore producing more diverse results. However, after seed reads are excluded, the heuristic feasible fraction still remains about $38$ times higher in this size range.

\begin{figure*}[t]
  \centering
  \includegraphics{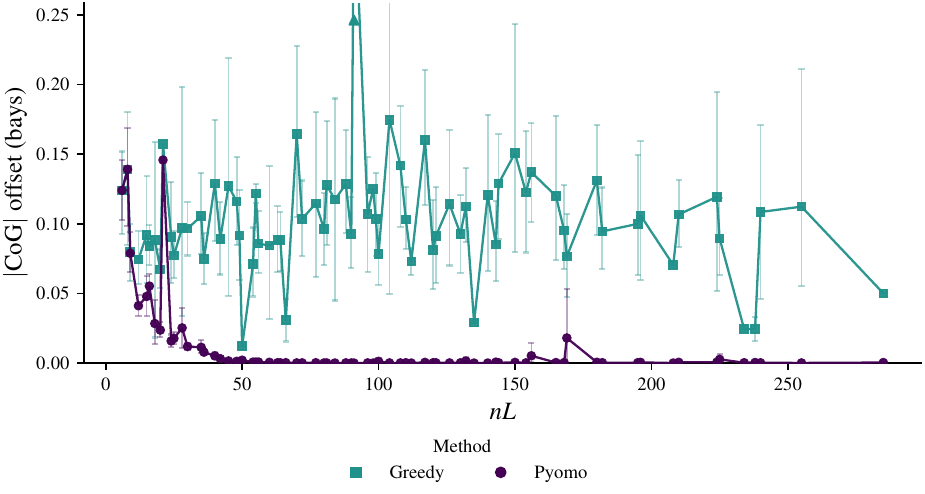}
  \caption{Phase-2 absolute centre-of-gravity offsets $|\mathrm{CoG}|$ for the \mname{Greedy} and \mname{Pyomo} classical methods. Original and reformulated software methods are combined. Points show the mean offset across rows at each observed value of $nL$. Error bars show 95\% row-level bootstrap confidence intervals on the mean. Offsets are given in bays, measured from the hold centre. To prevent extreme intervals from determining the scale, the upper display range is based on the 99th percentile of the confidence-interval endpoints. Triangles indicate means above this percentile-based threshold and intervals extending beyond the plot boundary are truncated.}\label{fig:phase2_cost_classical_benchmark_exploratory}
    \end{figure*}

The two classical methods are compared directly in Figure~\ref{fig:phase2_cost_classical_benchmark_exploratory}. \mname{Pyomo} returns substantially smaller $|\mathrm{CoG}|$ offsets than \mname{Greedy} at larger problem sizes, but the two are competitive for small $nL$, where the limited number of feasible placements leaves little room for optimisation to separate the methods. The widening gap at larger $nL$ sets the scale of the improvement that the annealer would need to recover to be competitive with the stronger classical baseline. \mname{Pyomo} used the $1100$ second time limit for almost all instances beyond $L = 13$ and therefore its reported costs for large instances are time-limited best-known solutions rather than proven optimal. For one instance at $nL = 169$ \mname{Pyomo} anomalously performs worse than the greedy solution. 

\section{Future directions}

The results suggest directions for future work. First, the clique-initialised embedding strategy could be refined further to combine its property of providing embeddings quickly~\cite{zbinden2020embedding, boothby2016fast} with the properties of heuristic embeddings~\cite{cai2014practical} which result in superior large-problem-size performance. One might construct an alternative constructive clique method that results in variable chain length, or selectively fix vs initialise certain variables to induce variability.

Future work might also apply an optimisation procedure that uses the degrees of freedom that exist in a domain-wall encoding to minimise the dynamic range that results from the combination of objective and penalties~\cite{mucke2025optimum, alessandroni2025alleviating}. The choice of the direction in which a domain wall runs, or the ordering of the discrete states described by each domain wall position are arbitrary, and therefore, can be permuted at will. An encoding could also be explored in which the domain wall variable describes the presence of a given ULD at each position, rather than the position taken by a ULD. An optimisation involving the reflection symmetry of the problem objective, not implemented here, could also be used---because the objective is equal with respect to reflection about the central position, one ULD can be fixed to lie on one side of the cargo bay, including the central position when $L$ is odd, without loss of representability. Such an optimisation would reduce the number of logical variables by $\lfloor L/2 \rfloor$ when the fixed ULD has size $\frac12$ or $1$. 
Furthermore, in large problems, a number of identical ULDs are present, opening the possibility of fixing the order of these by representing them with a two-hot variable. By reducing the precision of ULD masses, such cases would be more common and might find better solutions than in the high-precision case.
Searching over such representations of these problems could result in representations with significantly improved dynamic range and dynamical properties.

Second, annealer outputs could be used as starting points for subsequent classical local search. The results here indicate that annealing alone is not competitive with the classical reference solvers, but repeated sampling may still provide useful initial states for a hybrid workflow~\cite{booth2017partitioning, venturelli2019reverse}. This is practically relevant because, once a problem has been programmed, the marginal QPU time required for additional reads is small relative to programming and embedding overheads~\cite{dwave_operation_timing}. A useful exercise that we have not carried out in this work is to apply a form of error correction to invalid solutions, finding the closest valid state to an invalid sample, and therefore obtaining a larger set of valid solutions.

Finally, future work should investigate pruning insignificant couplings and equivalent encodings. Coefficients below the effective noise or DAC-discretisation floor~\cite{dwave_annealing_controls} could be removed to produce sparser logical graphs and smaller embeddings.

\section{Conclusion}

In this work, we carried out a large-scale study of a realistic-but-simplified aircraft container loading problem in which a pool of ULDs are selected and placed in an aircraft hold such that the mechanical moment applied to the aircraft is minimised and total weight of cargo taken aboard maximised. Such an optimised configuration should result in greater airline revenue both directly through the loading of valuable cargo and through improved fuel efficiency resulting from balanced cargo. To produce problems of size approachable by D-Wave annealers, we split the problem into two phases---the selection of cargo to take on board, and the spatial arrangement of said cargo. Both phases were formulated as quadratic unconstrained binary optimisation (QUBO) problems, with constraints incorporated as penalty terms.

In our formulation of these QUBO problems, we produced a dataset exploring a large combinatorial space of encoding strategies, embedding methods, penalty-setting methods, annealing methods, which produces a clear picture of the importance of choices taken in the use of an annealer. While the study of aircraft container loading is not unique to this work, it is used as a realistic problem on which to probe a wide range of settings one must choose. Comparisons between these choices are carried out over hundreds of thousands of problem-instance and solver-setting comparisons, allowing for far greater statistical power than achieved in a standard single-formulation comparison.

The most impactful improvements were those that made the problem more legible to the device without introducing comparable losses elsewhere. The clearest examples were the domain-wall encoding and related reformulations, which reduced logical-variable count while maintaining a faithful representation of the underlying optimisation problem. The degrees of freedom in domain-wall encoding also offer the potential to reduce dynamic range through further optimisation. By contrast, many other interventions improved one aspect of performance only by degrading another. For example, increasing penalties can raise the feasible fraction returned by the annealer, but once penalties dominate the Hamiltonian, the objective function becomes progressively less visible to the device. Likewise, increasing domain-wall multipliers can reduce the incidence of invalid domain-wall states while increasing the probability of collisions, with a net effect on feasibility that depends on problem size: a small loss for the smallest instances and a small gain for larger ones. A further tradeoff concerns the balance between obtaining feasible fraction and the quality of the best solution obtained from repeated sampling. While this work explored that tradeoff using three preset penalty levels, future work could investigate a broader continuum of penalty ratios and annealing settings in order to better characterise the balance between objective legibility, feasible fraction, and extreme-value statistics. This is particularly important because one of the practical advantages of D-Wave devices is the relatively low marginal cost of drawing repeated samples from the same embedded problem. Of course, the software error that set chain strength to four times the value intended by the default setting will have negatively impacted the dynamic range in this study and removing this error is perhaps the highest-impact change that could be made. Its effect on solution quality remains untested.

Across the study, formulation choice, embedding strategy, and annealing method all impacted performance, with reformulation and domain-wall encoding often improving embeddability and feasibility, and reverse annealing generally outperforming forward annealing when measured by the probability of obtaining a feasible solution, although at large phase-2 sizes this largely reflects retention of the feasible warm start. \mname{Pyomo} provided the strongest solution-quality baseline, whereas \mname{Greedy} provided a reference for the quality of solution that can be attained while exerting little computational effort. In comparisons conditioned on successful embedding and feasible sampling, the best feasible annealer sample frequently outperformed \mname{Greedy} at small problem sizes, supporting annealing as a possible component of a hybrid workflow rather than as a standalone industrial solver. Broadly, results suggest that while current annealers are not yet sufficiently mature to act as end-to-end solvers for industrial-scale combinatorial optimisation problems, they may find use as part of a wider solver pipeline, motivated by the broader-than-classical potential of annealers in idealised settings to provide high-quality seeds for use by powerful local classical solvers.

\clearpage

\section{Data availability}

The dataset analysed in this document is available on Zenodo~\cite{ecs_si_dataset}. The record includes raw problem-instance records for both \texttt{Advantage\_system6} and \texttt{Advantage2\_system1}, together with the post-processed tables used to generate the figures in this work. The analysis presented here uses only the \texttt{Advantage\_system6} records. We encourage the re-analysis and use of this data for future research projects.

\section{Acknowledgements}

We thank Jason Arvidson for overseeing the HPC cluster and annealer access used in this work. We also thank Robert Headley for help producing the figures, including Figure~\ref{fig:plane_schematic}. This work was funded by Innovate UK [10073838]. This project was funded and supported by the UK National Quantum Computing Centre [NQCC200921], which is a UKRI Centre and part of the UK National Quantum Technologies Programme (NQTP). We also acknowledge support from the EPSRC Hub for Quantum Computing via Integrated and Interconnected Implementations (QCI3) [EP/Z53318X/1].

\textit{AI use disclosure:} A range of models from Anthropic and OpenAI were used to assist with the generation and debugging of software used for data generation and processing, and also for the critical review of the manuscript. We take responsibility for all content.

\appendix

\refstepcounter{section}
\section*{\texorpdfstring{\thesection\quad Phase-2 embedding-attempt duration}{\thesection Phase-2 embedding-attempt duration}}\label{app:embedding-time}
\markboth{Appendix A\quad Phase-2 embedding-attempt duration}{Appendix A\quad Phase-2 embedding-attempt duration}
\addcontentsline{toc}{section}{\thesection{} Phase-2 embedding-attempt duration}

\begin{figure*}[!ht]
    \centering
    \includegraphics{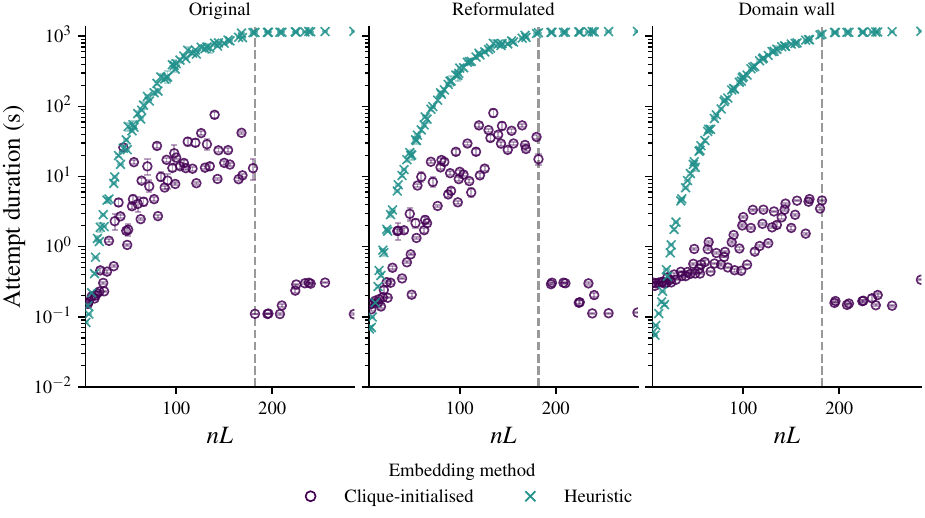}
    \caption{Phase-2 embedding-attempt duration by problem size. Panels are split by software version, and marker shape encodes embedding method. Points show the mean duration across successful and unsuccessful attempts with a recorded time at each observed value of $nL$, on a logarithmic y-axis, with 95\% row-level bootstrap confidence intervals on the mean. Heuristic attempts had an $1100$~s time limit, which they could overrun slightly. The dashed vertical line in each panel marks the largest observed $nL$ for which any embedding attempt succeeded for that software version, which is $nL=182$ for all three versions.}
    \label{fig:phase2_embedding_time_appendix}
\end{figure*}

Embedding-attempt duration is a one-off, per-instance preprocessing cost that affects the practical cost of using a quantum annealer. Since the embedding task is determined by the logical problem graph rather than the subsequent annealing schedule, Figure~\ref{fig:phase2_embedding_time_appendix} pools annealing and reverse-annealing rows. Recorded durations include both successful and unsuccessful attempts. Heuristic attempts were given a $1100$~s time limit, although the script exceeded this by around two minutes. Failed heuristic attempts lasted between $1100$ and $1225$~s. Successful heuristic durations also include the chain-shortening performed by \texttt{minorminer} after a valid embedding has been found, which often continues until the time limit. These durations therefore overstate the time needed to obtain an embedding. Clique-initialised attempts are substantially shorter across all software versions, including when only successful attempts are compared. Beyond the embeddable range, failed clique-initialised attempts are rejected almost immediately, taking about $0.1$ to $0.3$~s. The points to the right of the dashed lines therefore reflect the cost of rejection rather than of embedding. Clique-initialised attempts that required the fallback described in Section~\ref{sec:clique-embedding} took much longer than other clique-initialised attempts (median about $1$ to $2.5$ minutes, with durations up to about $6.5$ minutes). These attempts raise the plotted mean at the sizes where they occur, most visibly at $nL=45$ and $nL=140$ for the original encoding.

\clearpage

\refstepcounter{section}
\section*{\texorpdfstring{\thesection\quad Phase-2 broken-chain fraction}{\thesection Phase-2 broken-chain fraction}}\label{app:broken-chains}
\markboth{Appendix B\quad Phase-2 broken-chain fraction}{Appendix B\quad Phase-2 broken-chain fraction}
\addcontentsline{toc}{section}{\thesection{} Phase-2 broken-chain fraction}

\begin{figure*}[!ht]
    \centering
    \includegraphics{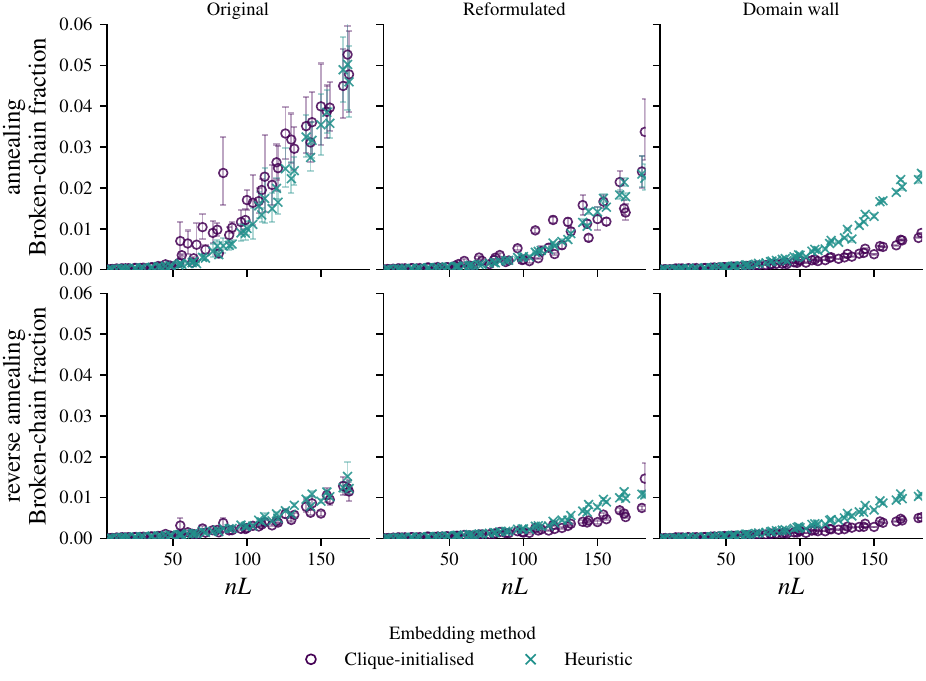}
    \caption{Phase-2 broken-chain fraction and problem size. Panels show solver method and software version and marker shape encodes embedding method. Points show empirical mean broken-chain fraction across rows at each observed value of $nL$, with 95\% row-level bootstrap confidence intervals on the mean. Groups containing fewer than $20$ rows are omitted.}
    \label{fig:phase2_broken_chain_fraction_appendix}
\end{figure*}

Broken chain fraction is a measure of the fraction of embedded chains that are invalid (not all $0$ or $1$) before a majority vote is used to unembed them. Figure~\ref{fig:phase2_broken_chain_fraction_appendix} shows that chain breaks generally increase in frequency with problem size. Clique-initialised embeddings have substantially lower broken-chain fractions than heuristic embeddings for the domain-wall encoding (about $0.3$ to $0.45$ times the heuristic value at large $nL$), and somewhat lower fractions for the reformulated encoding under reverse annealing. For the original encoding, the two are comparable, with higher fractions for clique-initialised embeddings under forward annealing. This domain-wall pattern is surprising when compared with the main Phase-2 feasibility results: for this encoding, heuristic embeddings achieve better feasibility despite having higher broken-chain fractions. The remaining feasibility gap must therefore also involve logical constraint satisfaction after unembedding, including collision constraints and penalty scaling. Since the default chain-strength rule depends only on the logical problem, both embedding types for a given instance receive the same chain strength. Differences in chain-strength settings therefore cannot explain the gap. One possible explanation, which is not tested here, is that the two embedding types distribute logical biases and couplings differently across physical qubits and couplers, making the domain-wall and collision constraints less legible to the device for clique-initialised embeddings.

Broken-chain fractions also differed between runs. In an earlier run of the same experiment on the same QPU, broken-chain fractions were $1.2$ to $1.9$ times lower ($1.35$ to $1.9$ times lower for reverse annealing), while chain lengths were unchanged. In the run reported here, rows annealed in August 2026 had broken-chain fractions $16$ to $18\%$ lower, at the median, than comparable rows annealed in September. Both differences may reflect device behaviour drifting over time, although the compared cohorts contain different instances.

\clearpage

\refstepcounter{section}
\section*{\texorpdfstring{\thesection\quad Retention of the reverse-annealing seed}{\thesection Retention of the reverse-annealing seed}}\label{app:seed-retention}
\markboth{Appendix C\quad Retention of the reverse-annealing seed}{Appendix C\quad Retention of the reverse-annealing seed}
\addcontentsline{toc}{section}{\thesection{} Retention of the reverse-annealing seed}

\begin{figure*}[!ht]
    \centering
    \includegraphics{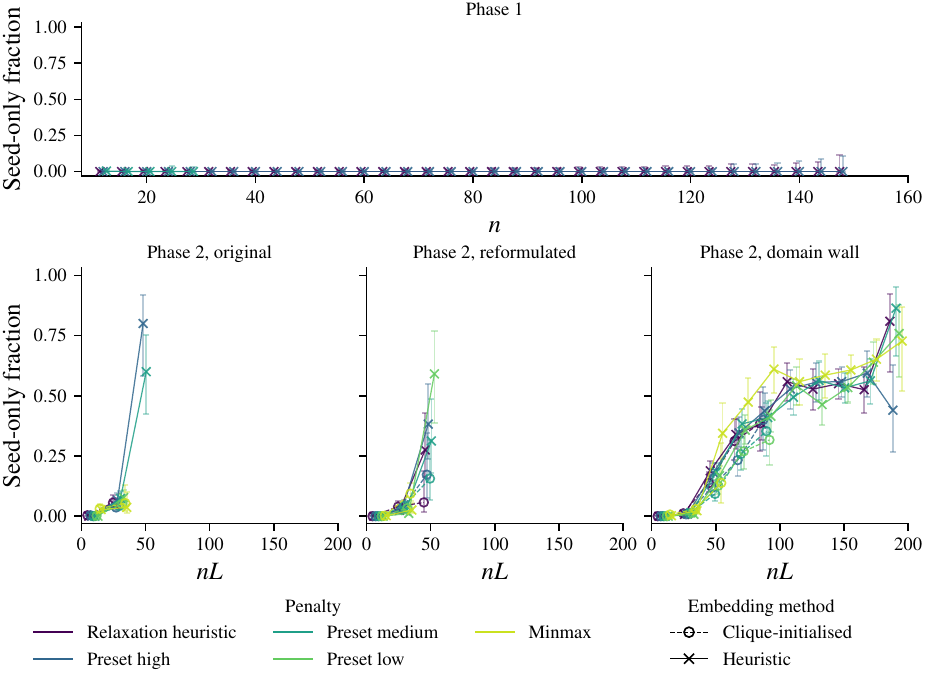}
    \caption{Fraction of reverse-annealing rows for which the seed is the only observed feasible solution. Rows are successfully embedded reverse-annealing runs with at least one feasible sample among their $1000$ reads. Phase~1 uses heuristic embeddings only, while phase~2 separates clique-initialised and heuristic embeddings. A row is classified as seed-only if every feasible sample matches the greedy seed in its decision variables, with slack variables ignored. Top: phase~1 at each observed value of $n$. Bottom: phase~2, with $nL$ grouped into bins of width $20$ ($0$--$19$, $20$--$39$, \ldots) and plotted at bin centres, with separate panels for each software version. Colour indicates the penalty method. Open circles and dashed lines denote clique-initialised embeddings, and crosses and solid lines denote heuristic embeddings. Points within each bin are offset horizontally for legibility. Error bars show 95\% row-level Wilson score intervals. Groups with fewer than $20$ rows are omitted. \mname{Minmax} was not run in phase~1, and \mname{Preset low} yielded no feasible reverse-annealing rows in that phase.}
    \label{fig:appendix_seed_retention}
\end{figure*}

Since every reverse-annealing run initialises the annealer in the greedy-obtained solution as a seed, sufficiently frozen dynamics might simply keep the annealer in an attractor defined by that seed state and, with high frequency, return that same seed. Figure~\ref{fig:appendix_seed_retention} shows the fraction of reverse-annealing rows for which the warm-start seed is the only feasible solution returned, conditional on at least one feasible sample. In phase 1, this occurred in only $1$ of $16{,}481$ rows. For phase 2, the fraction is near zero until $nL=40$ after which it increases significantly.

\clearpage
\printbibliography[title = References]

\end{document}